\documentclass[letterpaper,journal]{IEEEtran}
\usepackage{amsmath,amsfonts,amssymb}
\usepackage{algorithm,algorithmic}
\usepackage{array}
\usepackage[caption=false,font=normalsize,labelfont=sf,textfont=sf]{subfig}
\usepackage{textcomp}
\usepackage{stfloats}
\usepackage{url}
\usepackage{verbatim}
\usepackage{graphicx}
\usepackage{cite}
\usepackage{booktabs}
\usepackage{tabularx}
\usepackage{float}
\newtheorem{theorem}{Theorem}[section]
\newtheorem{proof}{Proof}[section]
\usepackage{hyperref}
\usepackage{orcidlink}
\usepackage{xcolor}
\usepackage{graphicx}

\begin{document}

\title{Peak AoI-Aware Resource Allocation for Non-Uniform Multi-UAV Cooperative Computing Networks
}

\author{Binghan Lei\orcidlink{0009-0002-4349-4146},~\IEEEmembership{Graduate Student Member,~IEEE,} Kui Xu\orcidlink{0000-0003-4830-8672},~\IEEEmembership{ Member,~IEEE,} Tao Zhou\orcidlink{0000-0001-6078-2575}, Xiaochen Xia\orcidlink{0000-0002-2186-4655},\\Yongming Huang\orcidlink{0000-0003-3616-4616},~\IEEEmembership{Fellow,~IEEE,} Shengheng Liu\orcidlink{0000-0001-6579-9798},~\IEEEmembership{Senior Member,~IEEE}
	\thanks{This article was accepted for publication in IEEE Transactions on Mobile Computing on December 11, 2026, doi: 10.1109/TMC.2026.3765591.}
	\thanks{
	This work was supported in part by the National Science and Technology Major Project under Grant No. 2024ZD1300200, in part by the National Natural Science Foundation of China under Grants 62471488, 62601882, 62671612, 62501642, and 62471486, and in part by the Natural Science Foundation of Jiangsu Province under Grants BK20252077 and BK20231485. (\textit{Corresponding author: Shengheng Liu.})
	
Binghan Lei is with the School of Information Science and Engineering, Southeast University, Nanjing 210096, China, and also with the College of Communication Engineering, Army Engineering University of PLA, Nanjing 210007, China.

Kui Xu, Tao Zhou, and Xiaochen Xia are with the College of Communication Engineering, Army Engineering University of PLA, Nanjing 210007, China.

Yongming Huang and Shengheng Liu are with the School of Information Science and Engineering, Southeast University, Nanjing 210096, China, and also with the Purple Mountain Laboratories, Nanjing 211111, China (e-mail: s.liu@seu.edu.cn).
	}
}

\IEEEpubid{%
	\parbox{\textwidth}{%
		\centering\footnotesize
		Copyright \copyright~2026 IEEE. Personal use of this material is permitted.
		Permission from IEEE must be obtained for all other uses, in any
		current or future media, including reprinting/republishing this
		material for advertising or promotional purposes, creating new
		collective works, for resale or redistribution to servers or lists,
		or reuse of any copyrighted component of this work in other works.%
	}%
}
\markboth{Journal of \LaTeX\ Class Files,~Vol.~14, No.~8, August~2021}%
{Shell \MakeLowercase{\textit{et al.}}: A Sample Article Using IEEEtran.cls for IEEE Journals}
\maketitle

\begin{abstract}
Low-altitude air-ground integrated networks are emerging as a promising paradigm for time-sensitive communication and computation services. In low-altitude scenarios with multiple unmanned aerial vehicles (UAVs), ground devices may experience uneven service conditions due to limited resources, channel dynamics, mobility, and stochastic task arrivals. These uneven conditions couple across wireless transmission, computing queues, service associations, and information freshness, giving rise to non-uniform low-altitude air-ground integrated networks (NU-LAGINs). In such networks, peak age of information (PAoI) naturally captures the worst-case information freshness under service non-uniformity, while minimizing system PAoI requires coupled decisions on communication, computation, service association, and UAV mobility. We therefore propose a joint resource allocation framework that decomposes the problem into communication and computation blocks and solves them alternately. For communication, we develop BCD-ADPG, a block coordinate descent method with an AoI-driven power control game that jointly optimizes topology, spectrum allocation, and transmit power while prioritizing high-AoI bottleneck devices. For computation, we propose MATSAC, a multi-agent twin soft actor-critic method with local observation inference that reconstructs missing global states from historical observations under partial observability and supports task offloading and trajectory design.
Extensive simulations show that the proposed framework outperforms baselines in reducing system PAoI across diverse non-uniform settings.
\end{abstract}


\section{Introduction}
\IEEEPARstart{T}{he} low-altitude economy has driven rapid growth in aerial applications, including drone-based logistics, urban air mobility, emergency response, and environmental monitoring. These applications demand communication and computing services that deliver wide-area coverage, low latency and high reliability. Low-altitude air--ground integrated networks (LAGINs) meet these requirements by deploying unmanned aerial vehicles (UAVs) as aerial base stations and edge computing nodes. UAVs offer high mobility, flexible deployment, and favorable line-of-sight (LoS) links, which effectively extend terrestrial infrastructure into three-dimensional low-altitude space \cite{1,2}. As aerial missions continue to expand in scale and complexity, they cover larger geographic areas and serve more ground devices. This trend makes coordination among multiple UAVs increasingly important. Multi-UAV cooperative architectures provide higher aggregate capacity, broader coverage, and greater resilience than single-UAV deployments, which positions them as a core component of next-generation LAGINs \cite{6,7}.

Network states in multi-UAV low-altitude networks often exhibit substantial spatial and temporal heterogeneity. Spectrum bandwidth and UAV computing resources are constrained, while ground devices are mobile and generate tasks with stochastic arrivals \cite{ning2023mobile}. Channel conditions vary with UAV locations and surrounding environments, computation workloads may become unevenly distributed among UAVs, and device-to-UAV associations change as devices move. These variations also lead to differences in information freshness across devices. Wireless transmission quality, computing queues, service associations, and information freshness are coupled: changing UAV positions or communication allocations can alter task arrivals at computing nodes and redistribute service loads. We refer to networks exhibiting these spatially uneven and time-varying service conditions as non-uniform low-altitude air--ground integrated networks (NU-LAGINs).

\IEEEpubidadjcol

In NU-LAGINs, information freshness often varies significantly across devices due to spatial and temporal heterogeneity. Age of Information (AoI) is a widely used metric for measuring the freshness of status updates \cite{yates2021age}. A network-average AoI objective can conceal severe staleness at poorly served devices \cite{13}. Peak Age of Information (PAoI) characterizes the age immediately before an informative status update arrives \cite{costa2016age}. Minimizing the maximum PAoI across devices focuses resource optimization on the devices with the poorest information freshness. Addressing such freshness bottlenecks is important for time-sensitive applications, such as emergency response and traffic control \cite{9}. This objective is therefore well suited to NU-LAGINs, where freshness degradation is often concentrated in a small subset of devices \cite{14,15}.

Previous studies have explored different aspects of UAV-assisted computing networks. Some studies have focused on jointly managing communication, computation, and deployment resources to address limited terminal computing capabilities \cite{16,17}. Trajectory-aware designs further coordinate UAV mobility with onboard communication and computing resources to mitigate information staleness in dynamic vehicular environments \cite{20}. NOMA-based designs further consider joint channel and power allocation under limited spectrum resources \cite{21}. Related UAV-MEC studies also integrate communication, computation, and trajectory decisions to support secure task execution against aerial eavesdropping \cite{lu2022secure,ding2024collaborative}. These studies demonstrate the value of coordinating wireless access, task processing, and UAV mobility, with resource allocation priorities shaped by the service objective. As non-uniform low-altitude networks become more complex, resource management needs to account for heterogeneous link conditions, computing workloads, and device associations across multiple UAVs. This motivates incorporating distributed decision-making into resource management to reduce reliance on centralized control.

Learning-based methods can support such coordination by allowing UAVs to adapt their decisions to changing network conditions. In cellular-connected UAV networks, deep reinforcement learning supports radio resource management and communication-aware path planning to improve connectivity and balance flight time against outage duration \cite{li2023radio,li2022path}. In UAV-assisted MEC, wireless transmission also affects task delivery and queueing delays, and online offloading methods combine learning with resource optimization to manage dynamic task queues \cite{ding2023online}. Coordinating multiple UAVs further requires accounting for how their individual decisions affect one another. Multi-agent reinforcement learning (MARL) has been used for freshness-oriented path planning and joint trajectory--resource allocation \cite{24,25}, while distributed multi-agent MEC designs also coordinate association, computing, offloading, and trajectories for energy-efficient task execution \cite{li2025energy}. In non-uniform low-altitude networks, however, differences in communication conditions, computing workloads, and device associations can give UAVs in different regions substantially different views of the network state. Local observations may not reveal remote congestion or freshness bottlenecks, making coordination across UAVs more difficult.

Collectively, these studies have advanced centralized and distributed resource optimization for multi-UAV networks, as summarized in Table~\ref{tab:related_work_comparison}. From the perspective of non-uniform low-altitude networks, however, two challenges remain. First, topology selection, spectrum allocation, and power control need to be coordinated with UAV trajectories and task offloading while prioritizing devices with severe information staleness. The challenge is to adapt these coupled decisions to uneven and changing service conditions under a system-wide PAoI objective. Second, each UAV has access to only partial network state information. In NU-LAGINs, local observations may not capture remote communication conditions, computing workloads, or device freshness, making coordinated decisions more difficult. The challenge is to infer missing network state information from historical observations to support coordinated PAoI minimization.

To address these challenges, this paper proposes a joint communication–computation optimization framework to minimize system-level PAoI, denotes as the maximum recorded AoI across all GMDs over the observation period. The communication module uses block coordinate descent with an AoI-driven power game (BCD-ADPG) to coordinate topology selection, spectrum allocation, and power control based on device freshness. The computation module employs multi-agent twin-critic soft actor--critic (MATSAC) with a local observation inference mechanism (LOIM) to support UAV trajectory adaptation and task offloading under observation asymmetry.

(1) We formulate a multi-UAV network model from the perspective of non-uniform low-altitude networks and pose a system-wide PAoI minimization problem that accounts for spectrum sharing, UAV mobility, and uneven device distributions.

(2) We propose a BCD-ADPG-based communication optimization module. By incorporating AoI-driven prioritization and distributed power adaptation, the module jointly updates topology, spectrum, and transmit power to prioritize devices experiencing severe information staleness under non-uniform service conditions.

(3)We propose a MATSAC-based computation optimization module augmented with the LOIM. LOIM infers unavailable network state information from historical data to support UAV trajectory adaptation and task offloading under partial observability.

The remainder of this paper is organized as follows. Section II presents the system model and problem formulation. Sections III and IV develop the communication and computation optimization frameworks, respectively. Section V provides simulation results, and Section VI concludes the paper.

\textit{Notation:}
Bold lowercase letters denote vectors (e.g., $\mathbf{p}$, $\mathbf{l}$).
$\|\cdot\|_2$ is the Euclidean norm and $[\cdot]^\mathsf{T}$ the transpose.
Calligraphic letters represent sets (e.g., $\mathcal{N}$, $\mathcal{U}$) with
$|\cdot|$ denoting cardinality. $\mathbb{E}[\cdot]$ is the expectation operator.

\begin{table*}[t]
	\caption{Comparison of Representative Studies on UAV-Assisted Networks}
	\label{tab:related_work_comparison}
	\centering
	\small
	\setlength{\tabcolsep}{3pt}
	\renewcommand{\arraystretch}{1.15}
	\begin{tabularx}{\textwidth}{@{}l >{\raggedright\arraybackslash}X *{7}{c}@{}}
		\toprule
		Reference & Research focus &
		\shortstack{AoI/PAoI} &
		\shortstack{Communication/\\access} &
		\shortstack{UAV trajectory} &
		\shortstack{Spectrum/time} &
		Power &
		\shortstack{Computing/\\offloading} &
		\shortstack{Learning-\\based} \\
		\midrule
		
		\cite{16} & AoI
		& $\checkmark$ & $\checkmark$ & $\checkmark$
		&  $\times$ &  $\times$
		& $\checkmark$ & $\checkmark$ \\
		
		\cite{17} & Energy
		& $\checkmark$ & $\checkmark$ & $\times$
		& $\checkmark$ & $\checkmark$
		& $\checkmark$ & $\times$ \\
		
		\cite{20} & Expected sum AoI
		& $\checkmark$ & $\checkmark$ & $\checkmark$
		& $\checkmark$ & $\times$
		& $\times$ & $\checkmark$ \\
		
		\cite{21} & Uplink throughput
		& $\times$ & $\checkmark$ & $\times$
		& $\checkmark$ & $\checkmark$
		& $\times$ & $\times$ \\
		
		\cite{lu2022secure} & Average secure computing capacity
		& $\times$ & $\checkmark$ & $\checkmark$
		& $\times$ & $\checkmark$
		& $\checkmark$ & $\times$ \\
		
		\cite{ding2024collaborative} & Energy
		& $\times$ & $\checkmark$ & $\checkmark$
		& $\checkmark$ & $\checkmark$
		& $\checkmark$ & $\checkmark$ \\
		
		\cite{li2023radio} & Ergodic outage duration
		& $\times$ & $\checkmark$ & $\times$
		& $\checkmark$ &  $\times$
		& $\times$ & $\checkmark$ \\
		
		\cite{li2022path} & Flight time and expected outage
		& $\times$ & $\times$ & $\checkmark$
		& $\times$ & $\times$
		& $\times$ & $\checkmark$ \\
		
		\cite{ding2023online} & Secure computing efficiency
		& $\times$ & $\checkmark$ & $\times$
		&  $\times$ &  $\times$
		& $\checkmark$ & $\checkmark$ \\
		
		\cite{24} & Weighted AoI
		& $\checkmark$ & $\checkmark$ & $\checkmark$
		& $\times$ & $\times$
		& $\times$ & $\checkmark$ \\
		
		\cite{25} & AoI, data collection, energy
		& $\checkmark$ & $\checkmark$ & $\checkmark$
		& $\times$ & $\times$
		& $\times$ & $\checkmark$ \\
		
		\cite{li2025energy} & Expected energy efficiency
		& $\times$ & $\checkmark$ & $\checkmark$
		& $\checkmark$ & $\checkmark$
		& $\checkmark$ & $\checkmark$ \\
		
		\midrule
		\textbf{This work} & System-wide PAoI
		& $\checkmark$ & $\checkmark$ & $\checkmark$
		& $\checkmark$ & $\checkmark$
		& $\checkmark$ & $\checkmark$ \\
		
		\bottomrule
	\end{tabularx}
\end{table*}

\section{System Model}

\begin{figure}[ht]
	\centering
	\includegraphics[width=\columnwidth]{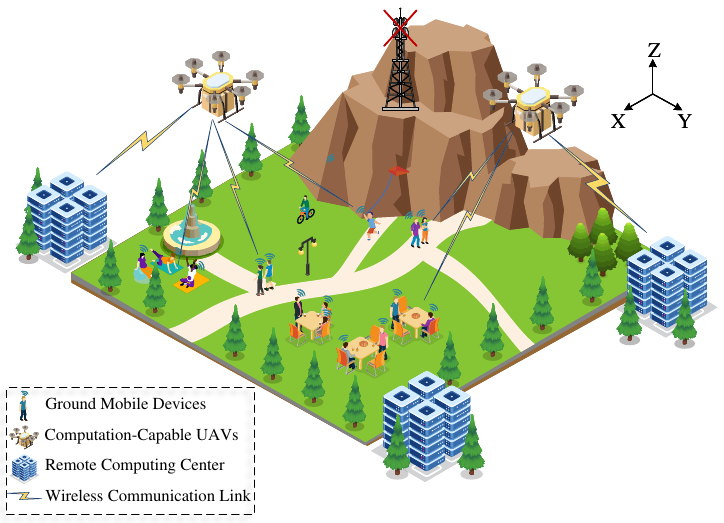} 
	\caption{A non-uniform low-altitude air-ground integrated network assisted by multiple UAVs}
	\label{fig:scenario}
\end{figure}

Signal blockage caused by mountainous terrain, together with possible damage to ground communication infrastructure, may prevent conventional wireless networks from providing reliable coverage in certain areas. To restore communication and computation services in these regions, a multi-UAV-assisted NU-LAGIN is deployed, as illustrated in Fig.~\ref{fig:scenario}, where UAVs serve as low-altitude aerial platforms that provide wireless connectivity and edge computing services. Ground mobile devices (GMDs) are unevenly distributed throughout the target area and continuously generate computation tasks. Given  the limited onboard computing resources of UAVs, a hierarchical computing architecture is adopted. Each UAV processes part of the received tasks locally and offloads the remaining tasks to remote edge servers connected through the backbone network.
The network is represented by a six-tuple $\langle \mathcal{U}, \mathcal{N}, \mathcal{M}, \mathcal{F}, \mathcal{T}, \tau \rangle$, where $\mathcal{U}$ is the set of UAVs with $u\in\mathcal{U}$, $\mathcal{N}$ is the set of GMDs with $n\in\mathcal{N}$, and $\mathcal{M}$ is the set of remote edge servers with $m\in\mathcal{M}$. The set $\mathcal{F}$ denotes the available frequency channels, and $\mathcal{T}$ denotes the set of time slots. For tractability, $\mathcal{T}$ is divided into $K$ equal-length time slots, each of duration $\tau$.

\subsection{Mobility Model}
Let $\mathbf{l}_u=[x_u,y_u,H_u]^\mathsf{T}$, $\mathbf{l}_n=[x_n,y_n,0]^\mathsf{T}$, and $\mathbf{l}_m=[x_m,y_m,0]^\mathsf{T}$ denote the three-dimensional coordinates of UAV $u\in\mathcal{U}$, GMD $n\in\mathcal{N}$, and edge server $m\in\mathcal{M}$, respectively. The UAV altitude $H_u$ is assumed fixed, while GMDs and edge servers are located on the ground. The mobility of GMDs follows a Gauss--Markov process \cite{31}:
\begin{equation}
	\begin{aligned}
		v_n^k &= \alpha_v v_n^{k-1} + (1-\alpha_v)\bar{v} + \sigma_v \sqrt{1-\alpha_v^2}\, \epsilon_{v_n}, \\
		\theta_n^k &= \alpha_\theta \theta_n^{k-1} + (1-\alpha_\theta)\bar{\theta} + \sigma_\theta \sqrt{1-\alpha_\theta^2}\, \epsilon_{\theta_n},
	\end{aligned}
	\label{eq:gmd_motion}
\end{equation}
where $v_n^k$ and $\theta_n^k$ denote the velocity and heading of GMD $n$ in time slot $k$, respectively; $\alpha_v,\alpha_\theta\in[0,1]$ determine the memory of the mobility process; $\bar v$ and $\bar\theta$ are the asymptotic mean velocity and direction; $\sigma_v$ and $\sigma_\theta$ characterize the intensity of random perturbations; and $\epsilon_{v_n},\epsilon_{\theta_n}\sim\mathcal{N}(0,1)$ are independent Gaussian random variables.
The positions of both GMDs and UAVs are updated in the same manner\cite{22,26}:
\begin{equation}
	\mathbf{l}_i^k = \mathbf{l}_i^{k-1} + v_i^{k-1} \tau
	\begin{bmatrix}
		\cos \theta_i^{k-1} \\
		\sin \theta_i^{k-1} \\
		0
	\end{bmatrix},\quad \forall i \in \mathcal{N} \cup \mathcal{U}.
	\label{eq:mobility_vector}
\end{equation}
where $v_i^{k-1}$ and $\theta_i^{k-1}$ are determined by the corresponding mobility model. For GMDs, they follow the Gauss--Markov process in \eqref{eq:gmd_motion}; for UAVs, they are generated by the MARL-based trajectory optimization described in Section~IV.

\subsection{Channel Model}
Given the UAV and GMD locations, the channel quality experienced by each GMD is determined by its distance and elevation angle relative to the serving UAV. Since these factors vary across the network, communication conditions can differ considerably among devices.
To accommodate both frequency reuse and multiple access, the available bandwidth is partitioned into a set of orthogonal subchannels, denoted by $\mathcal{F}=\{f_1,f_2,\ldots,f_{|\mathcal{F}|}\}$. Each UAV is allowed to access any subchannel in $\mathcal{F}$. Because the number of subchannels is substantially smaller than the total number of communication nodes, i.e., $|\mathcal{F}|\ll|\mathcal{U}|+|\mathcal{N}|$, efficient spectrum sharing becomes essential. We therefore adopt an OMA--NOMA transmission architecture, in which different subchannels remain orthogonal to eliminate inter-channel interference, while multiple users can simultaneously access the same subchannel through power-domain NOMA.
The network state is characterized through association and scheduling decisions. Specifically, a binary association variable $s_{n,u}^{k}$ is introduced for each time slot $k\tau$, where $s_{n,u}^{k}=1$ indicates that GMD $n$ is associated with UAV $u$, and $s_{n,u}^{k}=0$ otherwise. Based on the resulting associations, a binary scheduling variable $w_{n,u,f}^{k}$ is further defined. If UAV $u$ serves GMD $n$ on subchannel $f\in\mathcal{F}$ during time slot $k\tau$, then $w_{n,u,f}^{k}=1$; otherwise, $w_{n,u,f}^{k}=0$. Accordingly, the set of GMDs served by UAV $u$ on subchannel $f$ can be expressed as $\mathcal{N}_{u,f}^{k}=\{n\in\mathcal{N}\mid w_{n,u,f}^{k}=1\}$.
To simplify the notation, the time-slot index $k$ is omitted in the remainder of this section unless explicitly stated otherwise.

We model the UAV--GMD link as a quasi-static Rician fading channel, assuming that the duration of each transmission slot is much shorter than the channel coherence time \cite{24,32}. Under this assumption, the channel remains constant within a time slot and changes slowly across consecutive slots. The channel gain between UAV $u$ and GMD $n$ is
\begin{equation}
	g_{n,u} = |\hat g_{n,u} \, \beta_{n,u}|^2,
	\label{eq:channel_gain}
\end{equation}
where $\beta_{n,u} = \sqrt{\beta_0 d_{n,u}^{-\alpha_g}}$ denotes the large-scale path gain, $\beta_0$ is the reference gain at a unit distance, $\alpha_g>0$ is the path-loss exponent, and $d_{n,u}=\|\mathbf{l}_u-\mathbf{l}_n\|_2$ is the Euclidean distance between UAV $u$ and GMD $n$. The small-scale fading $\hat g_{n,u}$ follows a Rician model:
\begin{equation}
	\hat g_{n,u} =
	\sqrt{\frac{\Omega_{n,u}}{\Omega_{n,u}+1}} g_{n,u}^{\mathrm{LoS}}
	+
	\sqrt{\frac{1}{\Omega_{n,u}+1}} g_{n,u}^{\mathrm{NLoS}},
\end{equation}
where $g_{n,u}^{\mathrm{LoS}}$ denotes the deterministic LoS component, and $g_{n,u}^{\mathrm{NLoS}} \sim \mathcal{CN}(0,1)$ denotes the scattered component. The Rician factor is given by $\Omega_{n,u}=A_1\exp(A_2\theta_{n,u})$, where $A_1$ and $A_2$ are constants, and $\theta_{n,u}$ is the elevation angle:
\begin{equation}
	\begin{aligned}\theta_{n,u}=\arcsin\left(\frac{H_u}{d_{n,u}}\right)=\arcsin\left(\frac{H_u}{\|\mathbf{l}_u-\mathbf{l}_n\|_2}\right)\end{aligned}
\end{equation}

Since downlink data packets are typically much smaller than uplink traffic, the corresponding transmission delay is assumed negligible \cite{26}. We therefore focus on uplink communications. On each subchannel, multiple GMDs may simultaneously transmit to the same UAV using power-domain NOMA. At the receiver, the UAV applies successive interference cancellation (SIC) and decodes signals in descending order of channel gains \cite{21,27,33}. To ensure reliable SIC operation, the number of users sharing a subchannel is constrained by $|\mathcal{N}_{u,f}|\le N_{\max}$. Let the users in $\mathcal{N}_{u,f}$ be ordered in descending order of their channel gains, i.e., $g_{1,u} \ge g_{2,u} \ge \cdots \ge g_{|\mathcal{N}_{u,f}|,u}$. Under this decoding order, when the signal of GMD $n$ is decoded, signals from users with stronger channel gains have already been removed through SIC, whereas signals from users with weaker channel gains remain as residual intra-cell interference. The total interference experienced by GMD $n$ is given by
\begin{equation}
	\begin{aligned}
		I_n =
		&\underbrace{\sum_{i \in \mathcal{N}_n^{\mathrm{intra}}}
			w_{i,u,f} p_i g_{i,u}}_{I_n^{\mathrm{intra}}}
		+\\
		&\qquad \qquad \qquad\underbrace{\sum_{u^{\prime} \in \mathcal{U} \setminus \{u\}}
			\sum_{j \in \mathcal{N}_{u^{\prime},f}}
			w_{j,u^{\prime},f} p_j g_{j,u}}_{I_n^{\mathrm{inter}}}.
	\end{aligned}
\end{equation}
where $\mathcal{N}_n^{\mathrm{intra}}=\{i\in \mathcal{N}_{u,f}: g_{i,u}\le g_{n,u} \}$ denotes the set of users associated with UAV $u$ whose channel gains are weaker than that of GMD $n$ and $p_i,p_j$ denote the transmit powers of the corresponding GMDs.
Then, based on the Shannon capacity formula, the maximum achievable transmission rate between GMD $n$ and UAV $u$ is given by\cite{34}:
\begin{equation}
	R_{n,u} = B_f \log_2 \Bigg( 1 + \frac{p_n g_{n,u}}{\sigma^2 + I_n} \Bigg),
\end{equation}
where $B_f$ is the bandwidth of a single subchannel $f$, $B=\sum_{f\in\mathcal{F}}B_{f}$ is the total system bandwidth, $p_n$ denotes the transmit power of GMD $n$ and $\sigma^2$ is the noise power.
After receiving data from associated GMDs, each UAV forwards a portion of the workload to a remote edge server over orthogonal, interference-free subchannels. The corresponding UAV-to-MEC rate is
\begin{equation}
	R_{u,m}=B_f\log_2(1+\frac{p_ug_{u,m}}{\sigma^2})
\end{equation}
where $g_{u,m} = |\hat g_{u,m} \cdot \beta_{u,m}|^2$ denotes the channel gain between UAV $u$ and server $m$, and $p_u$ is the transmit power of UAV $u$.

\subsection{Information Freshness Model}
In a NU-LAGIN, information updates generated by different GMDs may experience substantially different delays due to variations in channel conditions, computation loads, device associations, and stochastic task arrivals. These differences directly affect the timeliness of the received information. We next characterize the information freshness of individual GMDs by jointly accounting for communication and computation delays.

\begin{figure}[ht]
	\centering
	\includegraphics[width=1.0\columnwidth]{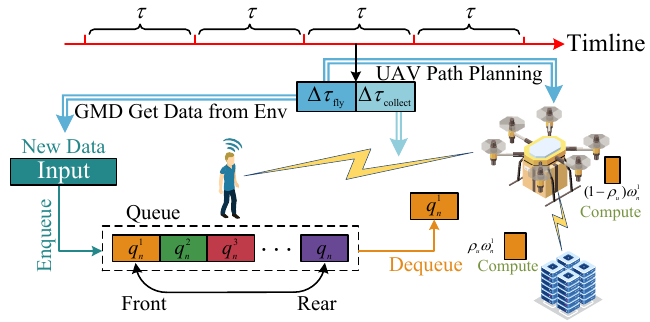}
	\caption{Integrated Computation-Communication Process under FIFO}
	\label{fig:timeline}
\end{figure}

Each GMD $n\in\mathcal{N}$ generates packets $q_n$ of size $\omega_n$, which are stored in a first-in first-out (FIFO) buffer with capacity $D_n^{\max}$. Packet arrivals follow a Poisson process with rate $\lambda_n$. Packets are served in arrival order, with completed packets leaving the queue and unfinished packets waiting for the next service cycle. New packets are dropped if there is not enough space in the buffer. UAVs operate in repeated service cycles consisting of a flying window $\Delta\tau_{\mathrm{fly}}$ for trajectory adjustment and a collection window $\Delta\tau_{\mathrm{collect}}$ for data gathering, both of which are integer multiples of the base slot $\tau$ \cite{32,35}. As described in Section~II-A, each UAV $u\in\mathcal{U}$ processes a fraction $1-\rho_u$ of its workload locally and offloads the rest to a remote MEC server. The resulting computation and communication process is illustrated in Fig.~\ref{fig:timeline}.

For a packet $q_n$, the associated delays are defined as follows: $t_{n,u}^\mathrm{tran}$ is the transmission delay from GMD $n$ to UAV $u$; $t_{u,m}^\mathrm{tran}$ is the UAV-to-MEC relay delay for the portion of data forwarded; $t^\mathrm{comp}_{u}$ and $t^\mathrm{comp}_{m}$ denote the local computation delay at the UAV and the computation delay at the MEC server, respectively:
\begin{equation}
	\begin{aligned}
		t_{n,u}^{\mathrm{tran}}
		&= \frac{\omega_n}{R_{n,u}},
		&
		t_{u,m}^{\mathrm{tran}}
		&= \frac{\rho_u\omega_n}{R_{u,m}},
		\\
		t_u^{\mathrm{comp}}
		&= \frac{(1-\rho_u)c_u\omega_n}{f_u},
		&
		t_m^{\mathrm{comp}}
		&= \frac{\rho_uc_m\omega_n}{f_m}.
	\end{aligned}
\end{equation}
where $f_u$ and $f_m$ are the CPU frequencies of UAV and MEC, and $c_u$ and $c_m$ denote the number of CPU cycles required to process one bit of the task at the UAV and MEC server, respectively. Similar to \cite{000610104600001}, we assume that the UAV and MEC server compute in parallel after both transmission stages are completed. The total processing delay of packet $q_n$ is
\begin{equation}
	T_n^\mathrm{delay}(q) = t_{n,u}^\mathrm{tran} + t_{u,m}^\mathrm{tran} + \max\{t^\mathrm{comp}_{u}, t^\mathrm{comp}_{m}\}.
	\label{eq14t_toal}
\end{equation}
Including queuing, the end-to-end delay of packet $q_n$ is
\begin{equation}
	T_n(q) = T_n^\mathrm{delay}(q) + T_n^\mathrm{queue}(q),
	\label{queue}
\end{equation}
where $T_n^\mathrm{queue}$ represents the accumulated waiting time in the FIFO buffer. 
We define the AoI of GMD $n$ at time $k\tau$ as the time elapsed since the generation of its latest fully processed informative packet. The AoI evolves as follows:
\begin{equation}
	\Delta_n^k =
	\begin{cases}
		T_n(q_n^{\text{last}}),
		& \mathcal{Q}_n^{\mathrm{done}}(k)\neq\varnothing,
		\\[2ex]
		\Delta_n^{k-1}+\tau,
		& \mathcal{Q}_n^{\mathrm{done}}(k)=\varnothing,
	\end{cases}
	\label{aoi}
\end{equation}
where $\mathcal{Q}_n^{\mathrm{done}}$ denotes the set of packets completed during time slot $k\tau$ and $q_n^{\text{last}}$ denotes the last completed packet. We define the system PAoI as $\Delta_{\mathrm{peak}}=\max_{1\leq k\leq K}\max_{n\in\mathcal{N}}\Delta_n^k$, which corresponds to the maximum recorded AoI across all GMDs over the observation period.
\subsection{Problem Formulation}
To reduce information staleness under non-uniform service conditions, we formulate a joint optimization problem that minimizes the system PAoI. Specifically, the system jointly optimizes the network association $\mathbf{s}$, spectrum allocation $\mathbf{w}$, GMD transmit power $\mathbf{p}$, task offloading ratio $\boldsymbol{\rho}$, and UAV positions $\mathbf{l}$. The problem is formulated as follows:
\begin{equation}
	\begin{split}
		\begin{aligned}
			\ & \min_{\mathbf{s},\mathbf{w},\mathbf{p},\boldsymbol{\rho},\mathbf{l}}
			\Delta_{\mathrm{peak}} \\
			\mathrm{s.t.}
			& \left\{
			\begin{aligned}
				& \sum_{u \in \mathcal{U}} s_{n,u} = 1, s_{n,u} \in \{0,1\}, && (\mathrm{a}) \\
				& \sum_{f \in \mathcal{F}} w_{n,u,f} = s_{n,u}, w_{n,u,f} \in \{0,1\}, && (\mathrm{b}) \\
				& |\mathcal{N}_{u,f}| \le N_{\max}, && (\mathrm{c})\\
				& p_n^{\min} \le p_n \le p_n^{\max}, && (\mathrm{d}) \\
				& 0 \le \rho_u \le 1, && (\mathrm{e}) \\
				& \| \mathbf{l}_u^{k} - \mathbf{l}_u^{k-1} \|_2 \le v_u^\mathrm{max} \tau, && (\mathrm{f}) \\
				& \| \mathbf{l}_u - \mathbf{l}_n \|_2 \le C_u^\mathrm{comm} s_{n,u}, \ n \in \mathcal{N}_{u,f}, && (\mathrm{g}) \\
				& T_n^\mathrm{delay} \le \Delta \tau_\mathrm{collect}, && (\mathrm{h
				}) \\
				& \mathbf{l}_u, \mathbf{l}_n \in \mathcal{L}, && (\mathrm{i})
			\end{aligned}
			\right.
		\end{aligned}
	\end{split}
	\label{eq:joint_opt_full_roman}
\end{equation}
where $\mathcal{L}=\{(x,y,h)\mid 0\leq x\leq X^{\max},0\leq y\leq Y^{\max},h=H_u\}$ denotes the map size, $v_u^{\max}$ is the maximum UAV speed, and $C_u^\mathrm{comm}$ represents the UAV communication radius. Constraints (a)–(i) ensure feasible UAV association, spectrum assignment, frequency resource limits, transmit power bounds, valid offloading ratios, UAV mobility, communication coverage, computation deadlines, and UAV position feasibility, respectively.
\begin{figure}[ht]
	\centering
	\includegraphics[width=1.0\columnwidth]{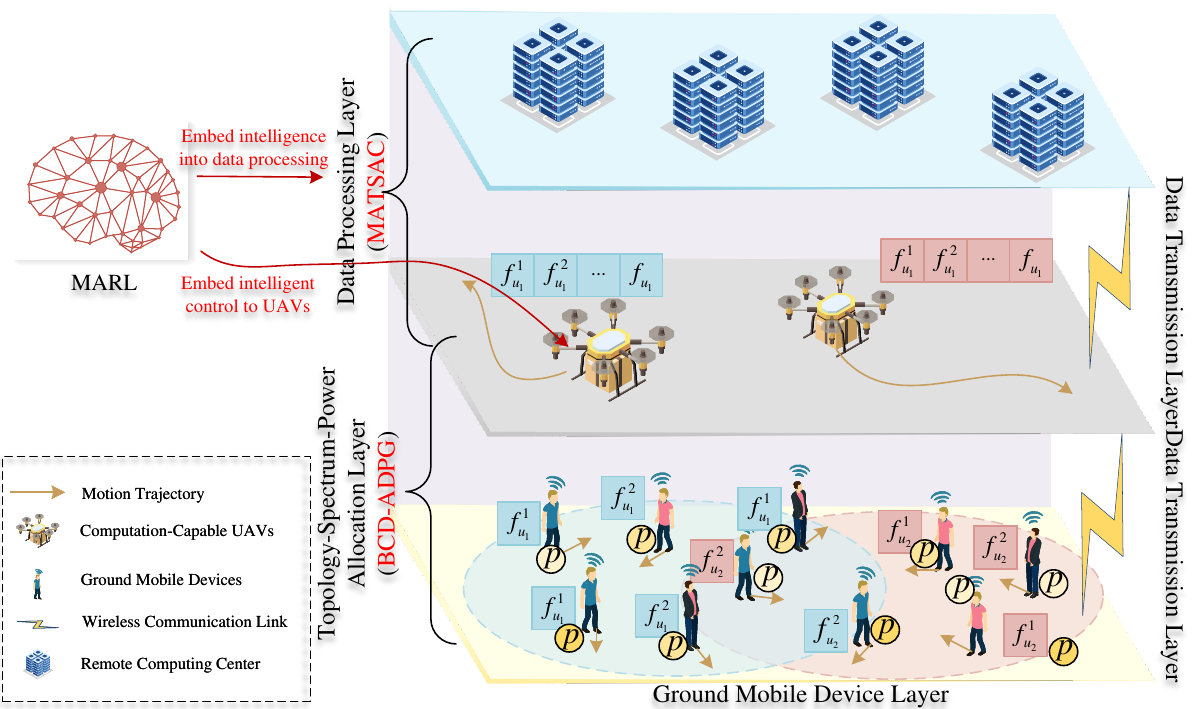}
	\caption{Schematic of the proposed framework for joint communication and computation optimization}
	\label{fig02}
\end{figure}

The problem in Eq.~\eqref{eq:joint_opt_full_roman} is non-convex and contains mixed-integer variables. Given that AoI equals $T_n(q_n^{\text{last}})$ when an update completes, reducing the end-to-end delay components can contribute to PAoI minimization. Therefore, to propose a tractable solution, we divide the decision variables into two blocks based on the delay components they govern. The first block  $(\mathbf{s},\mathbf{w},\mathbf{p})$ optimizes transmission rates to reduce communication delay, whereas the second block $(\boldsymbol{\rho},\mathbf{l})$  manages workload distribution to minimize computation and queuing delays. These blocks are coupled because UAV positions affect transmission rates, while communication decisions affect workload distribution and queue evolution.

From Eqs.~\eqref{eq14t_toal}--\eqref{aoi}, let $D_n^{k,\mathrm{other}}$ denote the non-transmission delays (computation $\max\{t_u^{\mathrm{comp}},t_m^{\mathrm{comp}}\}$, relay $t_{u,m}^{\mathrm{tran}}$, queuing $T_n^{\mathrm{queue}}$) if an update completes, or the age increment $\Delta_n^{k-1} + \tau$ otherwise. Since the transmission delay $t_{n,u}^{\mathrm{tran}} \ge 0$, we obtain
\begin{equation}
	\begin{aligned}
		\max_{k,n}\Delta_n^k
		&\leq
		\max_{k,n}
		\left(
		D_n^{k,\mathrm{other}}+t_{n,u}^{\mathrm{tran}}
		\right)\\
		&\leq
		\max_{k,n}D_n^{k,\mathrm{other}}
		+\sum_{k=1}^{K}\sum_{n\in\mathcal N}
		t_{n,u}^{\mathrm{tran}}.
	\end{aligned}
	\label{eq:age_upper_bound}
\end{equation}
Motivated by Eq.~\eqref{eq:age_upper_bound}, we adopt the aggregate transmission delay as a tractable surrogate for the communication-related contribution to the system PAoI. With \((\boldsymbol{\rho},\mathbf{l})\) fixed, the resulting communication subproblem is formulated as
\begin{equation}
	(\mathcal{P}1):
	\begin{aligned}
		& \min_{\mathbf{s}, \mathbf{w}, \mathbf{p}}
		&& \sum_{k=1}^{K} \sum_{n \in \mathcal{N}} t_{n,u}^\mathrm{tran} \\
		& \mathrm{s.t.}
		&& (\mathrm{a}), (\mathrm{b}), (\mathrm{c}), (\mathrm{d}), (\mathrm{f})
	\end{aligned}
	\label{eq:P1}
\end{equation}
Given the communication configuration from P1, the computation module optimizes UAV trajectories and offloading ratios to minimize the aggregate non-transmission delays $D_n^{k,\mathrm{other}}$. The resulting surrogate subproblem is formulated as
\begin{equation}
	\begin{aligned}
		(\mathcal{P}2): \quad
		\min_{\boldsymbol{\rho}, \mathbf{l}} \
		& \sum_{k=1}^{K} \sum_{n \in \mathcal{N}} D_n^{k,\mathrm{other}} \\
		\mathrm{s.t.} \quad
		& (\mathrm{e}), (\mathrm{f}), (\mathrm{g}), (\mathrm{h}), (\mathrm{i})
	\end{aligned}
	\label{eq:P2}
\end{equation}
In the following, we solve $(\mathcal{P}1)$ and $(\mathcal{P}2)$ separately. For $(\mathcal{P}1)$, we develop an AoI-driven topology, spectrum, and power allocation framework. For $(\mathcal{P}2)$, we design a MARL-based solution for trajectory and offloading optimization. The overall solution framework is shown in Fig.~\ref{fig02}.

\section{AoI-Driven Communication Resource Allocation}
In subproblem $(\mathcal{P}1)$, the transmission delay is inversely related to the communication rate, i.e., $t_{n,u}^{\text{tran}} \propto 1/R_{n,u}$. However, the unweighted sum-delay objective does not explicitly account for differences in the current information freshness across GMDs and may not adequately address freshness bottlenecks in non-uniform networks. We therefore adopt an AoI-weighted sum rate as a heuristic surrogate to incorporate freshness priorities into communication resource allocation. By assigning an AoI-driven weight to each GMD:
\begin{equation}
	R_{\mathrm{total}}
	= \sum_{n \in \mathcal{N}} \eta_n R_{n,u},
	\quad
	\eta_n = \frac{\Delta_n}{\max_{i \in \mathcal{N}} \Delta_i},
	\label{R_R}
\end{equation}
where $\eta_n$ is the normalized AoI weight. It should be noted that the objective in Eq.~\eqref{R_R} is a tractable heuristic surrogate for addressing information freshness bottlenecks \cite{10552896}. It is not mathematically equivalent to the original min–max objective. AoI weighting assigns greater priority to devices with higher AoI, encouraging communication resource allocation toward information freshness bottlenecks (see Appendix~A).
The weighted sum rate $R_{\text{total}}$ depends on the coupled variables $\mathbf{p}$, $\mathbf{w}$, and $\mathbf{s}$, as spectrum allocation dictates the interference for power control, power levels affect spectrum reuse, and topology determines NOMA grouping. This interdependence makes joint optimization challenging. We therefore adopt an alternating framework: transmit powers are updated via an ADPG, while topology and spectrum are optimized via BCD, forming the proposed BCD-ADPG algorithm.

\subsection{Power Game with Fixed \texorpdfstring{$\mathbf{s}$ and $\mathbf{w}$}{s and w}}
Once $\mathbf{w}$ and $\mathbf{s}$ are fixed, the interference structure of the network is fully specified. The communication performance then depends on the transmit power vector $\mathbf{p}=[p_1,\ldots,p_N]^\mathsf{T}$. Although increasing transmit power can improve the communication rate of an individual GMD, it also raises the interference experienced by others. If all users act selfishly to maximize $R_{n,u}$, the resulting power allocation tends toward a full-power operating point, which is generally inefficient from a network perspective \cite{36}. This interaction is modeled through the following AoI-driven power game:
\begin{equation}
	\mathcal{G}_{\mathrm{PA}} \triangleq \big( \mathcal{N}, \{p_n\}_{n \in \mathcal{N}}, \{\mu_n\}_{n \in \mathcal{N}} \big),
\end{equation}
For GMD $n$ associated with UAV $u$ on subchannel $f$, the utility function is defined as
\begin{equation}
	\mu_n
	= \eta_n R_{n,u} - \alpha I_n^{\mathrm{cost}},
\end{equation}
\begin{equation}
	I_n^{\mathrm{cost}}
	= \sum_{u^{\prime} \in \mathcal{U} \setminus \{u\}} \sum_{n^{\prime} \in \mathcal{N}_{u^{\prime},f}}
	w_{n^{\prime},u^{\prime},f} \cdot p_n \cdot g_{n,u^{\prime}}
\end{equation}
where $I_n^{\mathrm{cost}}$ quantifies the interference generated by GMD $n$ to other UAV cells, $\alpha$ controls the balance between communication performance and interference management. To simplify the subsequent derivation, we define
\begin{equation}
	C_n=\sum_{u^{\prime}\in\mathcal{U}\setminus\{u\}}\sum_{n^{\prime}\in\mathcal{N}_{u^{\prime},f}}w_{n^{\prime},u^{\prime},f}\cdot g_{n,u^{\prime}}
\end{equation}
where $C_n$ is independent of GMD $n$, it can be treated as a constant. Accordingly, $I_n^{\mathrm{cost}}$ can be written as $ I_n^{\mathrm{cost}} = p_n C_n$.
\begin{theorem}
	The game $\mathcal{G}_{\mathrm{PA}}$ admits at least one solution in the form of a Nash equilibrium, denoted by $\mathbf{p}^*$.
\end{theorem}
\begin{proof}
	See Appendix B.
\end{proof}

\begin{theorem}
	If the strategy satisfies the implicit admission control condition of the upper-layer
	\[
	\sum_{i\in\mathcal{N}_n^\mathrm{intra}\cup\mathcal{N}_{u^{\prime},f}}g_{i,u}\leq \kappa g_{n,u},\quad\kappa<1 ,
	\]
	the game $\mathcal{G}_{\mathrm{PA}}$ is guaranteed to admit a unique Nash equilibrium.
\end{theorem}
\begin{proof}
	See Appendix C.
\end{proof}

For a given power profile $\mathbf{p}_{-n}$, the best-response function
\begin{equation}
T_n(\mathbf{p}_{-n})=\arg\max_{p_n}\mu_n(p_n,\mathbf{p}_{-n})
\end{equation}
specifies the utility-maximizing transmit power of GMD $n$ within the feasible interval $[p_n^{\min},p_n^{\max}]$. The corresponding bounds on $\alpha$ follow from the conditions under which the best-response solution reaches $p_n^{\min}$ or $p_n^{\max}$:
\begin{equation}
	\begin{cases}
		\alpha_{\min}=\frac{B_f\eta_n}{\ln2\cdot C_n\left(p_n^{\max}+\frac{I_n+\sigma^2}{g_{n,u}}\right)}\\
		\alpha_{\max}=\frac{B_f\eta_n}{\ln2\cdot C_n\left(p_n^{\min}+\frac{I_n+\sigma^2}{g_{n,u}}\right)}
	\end{cases}
\end{equation}
Given the feasible range of $\alpha$, we introduce a scaling factor $\psi\in[0,1]$ and express $\alpha$ as
\begin{equation}
	\alpha=\psi \alpha_{\min} +(1-\psi)\alpha_{\max}
\end{equation}
Since the network state varies over time, the appropriate value of $\psi$ may also change. To keep the online optimization tractable, $\psi$ is discretized with a step size of $0.1$, and the value that maximizes the system utility is selected through grid search.

\subsection{Performance Analysis of Nash Equilibrium}
In NU-LAGINs, the interplay among communication conditions, computation workloads, and device associations may cause the equilibrium of the proposed power allocation game $\mathcal{G}_{\mathrm{PA}}$ to differ from the system optimum. To assess the resulting efficiency loss, we compare the ADPG equilibrium against two benchmarks: an analytical upper bound and a centralized numerical solution. These three operating points establish a hierarchical framework for evaluating power allocation performance, as detailed in Section~V.

\subsubsection{Analytical Performance Bound}
For fixed $\mathbf{s}$ and $\mathbf{w}$, consider the centralized power allocation problem \begin{equation}
	R^* = \max_{\mathbf{p}\in\mathcal{P}_p}
	R_{\mathrm{total}}(\mathbf{p}),
\end{equation}
where $\mathcal{P}_p=\prod_{n\in\mathcal{N}}[p_n^{\min},p_n^{\max}]$. Since the objective remains non-convex in $\mathbf{p}$, the optimal solution is difficult to characterize. Instead, an analytical upper bound can be obtained from the inequalities $p_n\leq p_n^{\max}$ and $I_n\geq 0$:
\begin{equation}
	R_{n,u}
	\leq
	B_f\log_2\!\left(
	1+\frac{p_n^{\max}g_{n,u}}{\sigma^2}
	\right).
\end{equation}
By aggregating the weighted rates of all GMDs according to their AoI weights, we obtain the interference-free upper bound:
\begin{equation}
	R^* \leq R^{\mathrm{UB}}
	=
	\sum_{n\in\mathcal{N}} \eta_n B_f
	\log_2\!\left(
	1+\frac{p_n^{\max}g_{n,u}}{\sigma^2}
	\right),
	\label{eq:UB}
\end{equation}
which removes all co-channel interference while preserving $\mathbf{s}$, $\mathbf{w}$, and the AoI weighting. The resulting $R^{\mathrm{UB}}$ serves as a computable upper bound on the achievable throughput. Comparing $R^{\mathrm{UB}}$ with practical operating points reveals the throughput loss caused by interference, which can be substantial in NU-LAGINs due to the uneven distribution of interference across the network.

\subsubsection{Numerical Performance Benchmark}
The upper bound $R^{\mathrm{UB}}$ is obtained under interference-free assumptions and therefore may be overly optimistic. To provide a tighter performance reference, we solve the centralized power allocation problem via the weighted minimum mean square error (WMMSE) \cite{5756489} (see Appendix C) and denote the resulting weighted sum rate by
\begin{equation}
	R^{\mathrm{WMMSE}}
	=
	R_{\mathrm{total}}(\mathbf{p}^{\mathrm{WMMSE}}),
\end{equation}
where $\mathbf{p}^{\mathrm{WMMSE}}$ denotes the power vector returned by WMMSE. Since the problem is non-convex, WMMSE converges to a Karush--Kuhn--Tucker (KKT) point rather than the global optimum. Accordingly, $R^{\mathrm{WMMSE}}$ serves as a centralized numerical benchmark. Together with the ADPG equilibrium and the analytical upper bound, it completes a three-level framework for performance evaluation.

\subsection{Topology--Spectrum Allocation with Fixed \texorpdfstring{$\mathbf{p}$}{p}}
With transmit powers fixed at the Nash equilibrium, the remaining optimization variables are the topology and spectrum decisions, represented by $\mathbf{s}$ and $\mathbf{w}$. Since the number of feasible configurations increases exponentially with network size, exhaustive search quickly becomes impractical. To address this issue, topology and spectrum allocation are optimized in an alternating manner. Spectrum assignments are updated for a given topology, after which UAV associations are refined based on the updated spectrum configuration. Iteration continues until the weighted sum rate converges. To ensure feasibility, each update is subject to the admission control condition
\begin{equation}
	\sum_{i\in\mathcal{N}_n^\mathrm{intra}\cup\mathcal{N}_{u^{\prime},f}} g_{i,u} \leq \kappa g_{n,u}, \quad \kappa < 1
\end{equation}
Any candidate configuration that violates this condition is excluded from further consideration. Beyond preserving feasible topology--spectrum assignments, the condition also guarantees the existence and uniqueness of the Nash equilibrium in the subsequent power game, as established in Theorems~1--2. In addition, it limits excessive interference on weak-channel GMDs, which is particularly important in non-uniform low-altitude networks where channel conditions can vary substantially across the coverage area.

The proposed BCD-ADPG algorithm alternates between the power control and topology--spectrum blocks. Since the feasible set associated with $\mathbf{s}$ and $\mathbf{w}$ is finite, the inner BCD procedure converges after a finite number of updates. At each outer iteration, the objective value $R_{\mathrm{total}}$ is non-decreasing and remains upper-bounded by $R^{\mathrm{UB}}$, ensuring convergence of the alternating optimization process. For implementation efficiency, the algorithm stops when the increase in $R_{\mathrm{total}}$ becomes smaller than a threshold $\varepsilon_R$ or when the maximum number of iterations $I_{\max}$ is reached. The overall procedure is summarized in Algorithm~\ref{alg:AoI_driven_bcd}.

\begin{algorithm}[t]
	\caption{Block Coordinate Descent with ADPG (BCD-ADPG)}
	\label{alg:AoI_driven_bcd}
	\begin{algorithmic}[1]
		\STATE \textbf{Input:} maximum iterations $I_{\max}$, convergence threshold $\varepsilon_R$
		\STATE \textbf{Initialize:} $(\mathbf{p}^{(0)}, \mathbf{w}^{(0)}, \mathbf{s}^{(0)})$, compute $R_{\mathrm{total}}^{(0)}$
		
		\FOR{$i = 1$ \TO $I_{\max}$}
		\STATE $R_{\mathrm{old}} \gets R_{\mathrm{total}}^{(i-1)}$
		
		\STATE \textbf{Block 1: Topology--Spectrum Update (inner BCD)}
		\STATE Fix $\mathbf{p}^{*(i-1)}$
		\REPEAT
		\FOR{each GMD $n \in \mathcal{N}$}
		\STATE Fix $\mathbf{s}$; set $w_n^* = \arg\max_{f \in \mathcal{F}} R_{\mathrm{total}}$ (subject to admission control)
		\STATE Fix $\mathbf{w}$; set $s_n^* = \arg\max_{u \in \mathcal{U}} R_{\mathrm{total}}$ (subject to admission control)
		\ENDFOR
		\UNTIL{no GMD changes its allocation}
		\STATE Output $(\mathbf{w}^{*(i)}, \mathbf{s}^{*(i)})$
		
		\STATE \textbf{Block 2: Power Control Update (ADPG)}
		\STATE Fix $(\mathbf{w}^{*(i)}, \mathbf{s}^{*(i)})$
		\REPEAT
		\FOR{each GMD $n \in \mathcal{N}$}
		\STATE $p_n \gets \arg\max_{p_n \in [p_n^{\min}, p_n^{\max}]} \mu_n(p_n, \mathbf{p}_{-n})$
		\ENDFOR
		\UNTIL{$\|\mathbf{p} - \mathbf{p}^{\mathrm{prev}}\|_\infty \le \varepsilon_p$}
		\STATE $\mathbf{p}^{*(i)} \gets \mathbf{p}$
		
		\STATE Compute $R_{\mathrm{total}}^{(i)}$
		\IF{$|R_{\mathrm{total}}^{(i)} - R_{\mathrm{old}}| \le \varepsilon_R$}
		\STATE \textbf{break}
		\ENDIF
		\ENDFOR
		
		\STATE \textbf{Output:} $(\mathbf{p}^*, \mathbf{w}^*, \mathbf{s}^*)$
	\end{algorithmic}
\end{algorithm}

\section{MARL-Based Computation Delay}
\subsection{POMDP}
The information available to each UAV in a NU-LAGIN is inherently local. Owing to the uneven distribution of GMDs and the dynamic evolution of service associations, different UAVs may observe substantially different portions of the network state. This observation asymmetry motivates modeling the computation subproblem $(\mathcal{P}2)$ as a partially observable Markov decision process (POMDP). In this formulation, each UAV selects trajectory and offloading actions based on its local observation, and the POMDP is formally represented as
\begin{equation}
	\langle \mathcal{U}, \mathcal{Z}, \{\mathcal{A}_u\}_{u \in \mathcal{U}}, \{\mathcal{O}_u\}_{u \in \mathcal{U}}, \mathcal{P}, \mathcal{R}, \gamma \rangle,
	\label{eq21}
\end{equation}
where $\mathcal{U}$ denotes the set of UAV agents, $\mathcal{Z}$ is the global state space, and $\gamma\in[0,1)$ is the discount factor. At each decision epoch, UAV $u$ selects an action $a_u\in\mathcal{A}_u$ according to its local observation $o_u\in\mathcal{O}_u$. The resulting joint action drives the state evolution through the transition function $\mathcal{P}$, while the shared reward $\mathcal{R}_u$ encourages cooperative behavior among UAVs. The state, observation, action, and reward spaces are detailed below.
\subsubsection{Observation Space \texorpdfstring{$\mathcal{O}$}{O} and LOIM}
The observation asymmetry described above poses a challenge for the computation subproblem: a UAV may fail to account for GMDs with high staleness when making trajectory and offloading decisions. To address this issue, we introduce a local observation inference mechanism (LOIM), which reconstructs missing global context from each UAV's historical observation sequence. For each GMD $n$, UAV $u$ maintains a belief state that combines real-time measurements (when $n$ is within communication range), the most recent known status from prior encounters, and an inferred AoI estimate for periods when the device is unobserved. This approach reduces the impact of partial observability without requiring inter-UAV communication or centralized information sharing. With LOIM, the observation vector of UAV $u$ at time slot $k$ is constructed as follows:
\begin{itemize}
	\item {UAV Motion:} current velocity $\mathbf{v}_u=[v_x,v_y]^\mathsf{T}$.
	
	\item {Inter-UAV Distances:} distances $d_{u,u'}$ to all other UAVs $u' \in \mathcal{U}\setminus{u}$.
	
	\item {Ground Node Communication Status(LOIM):} for each GMD $n$, a communication status indicator $b_{u,n}$, where $b_{u,n}=1$ for currently observable devices, $b_{u,n}=0.5$ for devices that have been observed previously but are currently outside the communication range, and $b_{u,n}=0$ for devices that have never been observed.
	
	\item {Communication Time Difference(LOIM):} the elapsed time since the last successful communication with GMD $n$: $(k - k_{u,n}^{\mathrm{last}})\tau$, where $k_{u,n}^{\mathrm{last}}$ is the time slot of last communication.
	
	\item {AoI Belief(LOIM):} an estimated AoI for GMD $n$
	\begin{equation}
		\hat{\Delta}_{u,n} =
		\begin{cases}
			\Delta_n, & b_{u,n}=1,\\[1pt]
			(k - k_{u,n}^{\mathrm{last}})\tau + \Delta_n^{\mathrm{last}}, & b_{u,n} \in \{0.5,0\},
		\end{cases}
	\end{equation}
	where $\Delta_n^{\mathrm{last}}$ is the AoI at the last successful communication.
	
	\item {UAVs-GMDs Distance Estimation(LOIM):} the estimated distance $d_{u,n}$, set to the current distance when $b_{u,n}=1$, the last known position when $b_{u,n}=0.5$, and a sentinel value of $-0.001$ when $b_{u,n}=0$.
	
\end{itemize}

\subsubsection{State Space \texorpdfstring{$\mathcal{Z}$}{Z}}
During centralized training, the global state $\mathbf{z}$ is formed by aggregating the local observation vectors of all UAVs:
\begin{equation}
	\mathbf{z} = [\mathbf{o}_1^{\mathsf{T}}, \mathbf{o}_2^{\mathsf{T}}, \ldots, \mathbf{o}_{|\mathcal{U}|}^{\mathsf{T}}]^\mathsf{T},
\end{equation}

\subsubsection{Action Space \texorpdfstring{$\mathcal{A}$}{A}}
Each UAV $u$ chooses a continuous action vector  $\mathbf{a}_u=[v_u,\theta_u,\rho_u]^\mathsf{T}$, consisting of its flight speed, heading angle, and task offloading ratio. The joint action is denoted by $\mathbf{a}=[\mathbf{a}_1^{\mathsf{T}},\ldots,\mathbf{a}_{|\mathcal{U}|}^{\mathsf{T}}]^{\mathsf{T}}$.

\subsubsection{Reward Function \texorpdfstring{$\mathcal{R}$}{R}}
All UAVs share a common reward defined as the negative maximum device AoI at each decision step:
\begin{equation}
	r_u = -\max_{n \in \mathcal{N}} \Delta_n,
\end{equation}
which directly reflects the maximum device AoI at each decision step and evaluates the combined effects of communication allocation, UAV trajectories, and task offloading. It provides freshness-based feedback for policy learning, complementing the AoI-weighted sum-rate surrogate adopted in $(\mathcal{P}1)$.

\begin{algorithm}[ht]
	\caption{Multi-Agent Twin Soft Actor-Critic (MATSAC)}
	\label{alg05}
	\begin{algorithmic}[1]
		\STATE \textbf{Initialize:} For each UAV $u\in\mathcal{U}$, initialize policy $\pi_{\theta_u}$, twin critics $\mathcal{Q}_{\phi_{u1}},\mathcal{Q}_{\phi_{u2}}$, their target networks, entropy coefficient $\zeta$, and replay buffer $\mathcal{D}$.
		\STATE \textbf{Set Hyperparameters:} Set the maximum number of episodes, maximum steps per episode, learning rates, and actor update interval $I_{\mathrm{actor}}$.
		\FOR{$\mathrm{episode} = 1$ to $\mathrm{MaxEpisode}$}
		\STATE Reset the environment and obtain initial observations.
		\FOR{$\mathrm{step} = 1$ to $\mathrm{MaxStep}$}
		\FOR{each UAV $u = 1$ to $|\mathcal{U}|$}
		\STATE Sample action $\mathbf{a}_u \sim \pi_{\theta_u}(\cdot|\mathbf{o}_u)$.
		\ENDFOR
		\STATE Update UAV positions according to the movement actions.
		\STATE Update communication variables $(\mathbf{s},\mathbf{w},\mathbf{p})$ via Algorithm~\ref{alg:AoI_driven_bcd}.
		\STATE Process tasks using the selected offloading ratios, compute reward $\mathbf{r}$, and obtain the next observation $\mathbf{o}'$.
		\STATE Store $(\mathbf{o}, \mathbf{a}, \mathbf{r}, \mathbf{o}')$ in replay buffer $\mathcal{D}$.
		\FOR{each UAV $u = 1$ to $|\mathcal{U}|$}
		\STATE Sample a minibatch from $\mathcal{D}$.
		\STATE Compute target $y_u$ using Eq.~\eqref{eq26}.
		\STATE Update critics by minimizing $\mathcal{L}_{\mathrm{critic}}$ in Eq.~\eqref{eq25}.
		\STATE Soft-update target critics via Eq.~\eqref{eq33}.
		\IF{$\mathrm{mod}(\text{step}, I_{\mathrm{actor}})=0$}
		\STATE Update entropy coefficient $\zeta$ via Eq.~\eqref{eq28}.
		\STATE Update actor by minimizing $\mathcal{L}_{\mathrm{actor}}$ in Eq.~\eqref{eq27}.
		\STATE Soft-update target actor via Eq.~\eqref{eq34}.
		\ENDIF
		\ENDFOR
		\ENDFOR
		\ENDFOR
		\STATE \textbf{Output:} Learned policies $\{\pi_{\theta_u}\}_{u\in\mathcal{U}}$ and twin critics $\{\mathcal{Q}_{\phi_{u1}},\mathcal{Q}_{\phi_{u2}}\}_{u\in\mathcal{U}}$.
	\end{algorithmic}
\end{algorithm}

\subsection{MATSAC Algorithm}
\begin{figure}[ht]
	\centering
	\includegraphics[width=1.0\columnwidth]{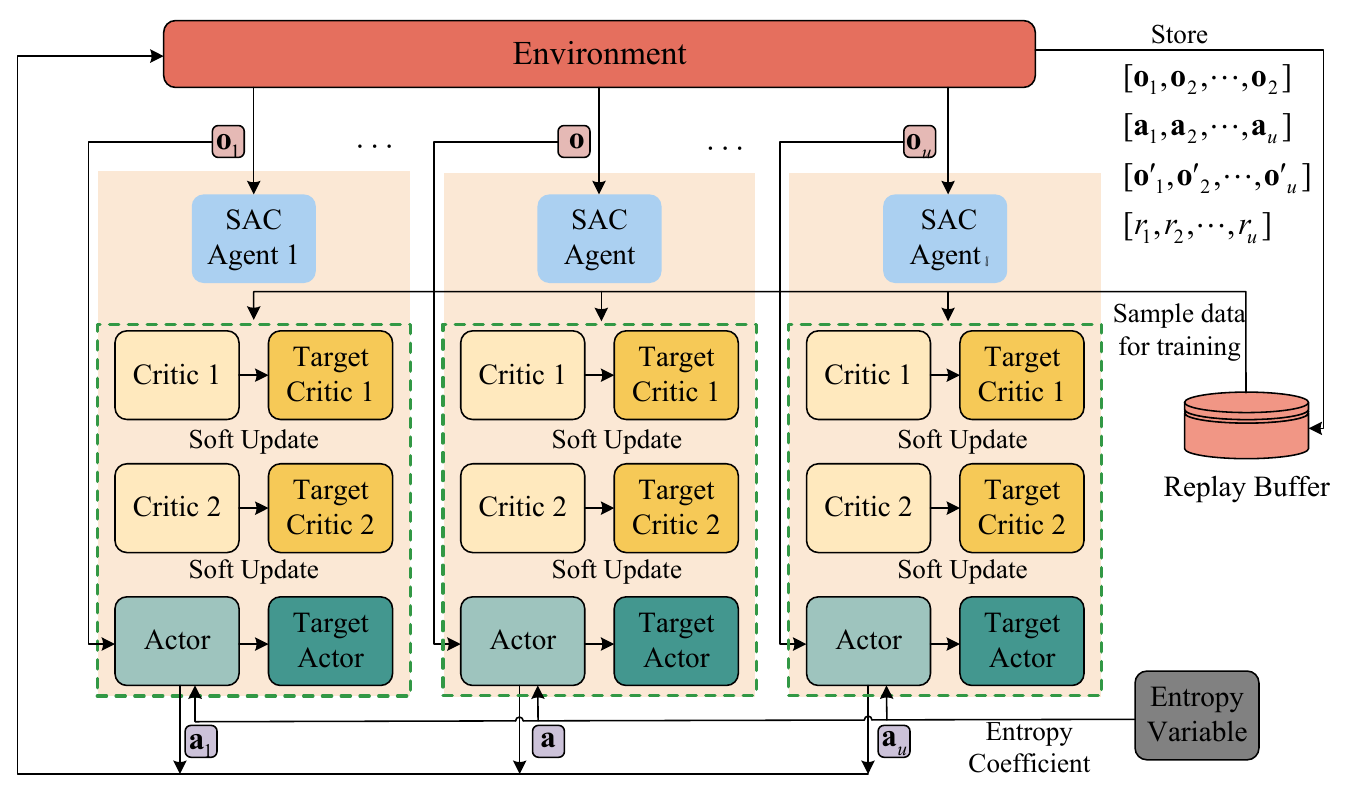}
	\caption{MATSAC Algorithm Framework}
	\label{fig03}
\end{figure}

Solving this POMDP requires addressing exploration, inter-agent coordination, and partial observability in a non-stationary environment with continuous actions. We adopt the multi-agent soft actor-critic (MASAC) framework with two enhancements. First, LOIM augments local observations to address observation asymmetry in non-uniform low-altitude networks. Second, twin critics replace the single critic to mitigate overestimation bias, forming the proposed multi-agent twin soft actor-critic (MATSAC). The overall architecture is illustrated in Fig.~\ref{fig03}.

Inspired by Double Q-learning, each UAV $u \in \mathcal{U}$ maintains two independent critic networks, $\mathcal{Q}_{\phi_{u1}}$ and $\mathcal{Q}_{\phi_{u2}}$ in MATSAC. The use of double Q-value estimation reduces overestimation bias in policy evaluation. The critics are trained by minimizing the Bellman error:
\begin{figure*}[ht]
	\centering
	\includegraphics[width=0.75\textwidth]{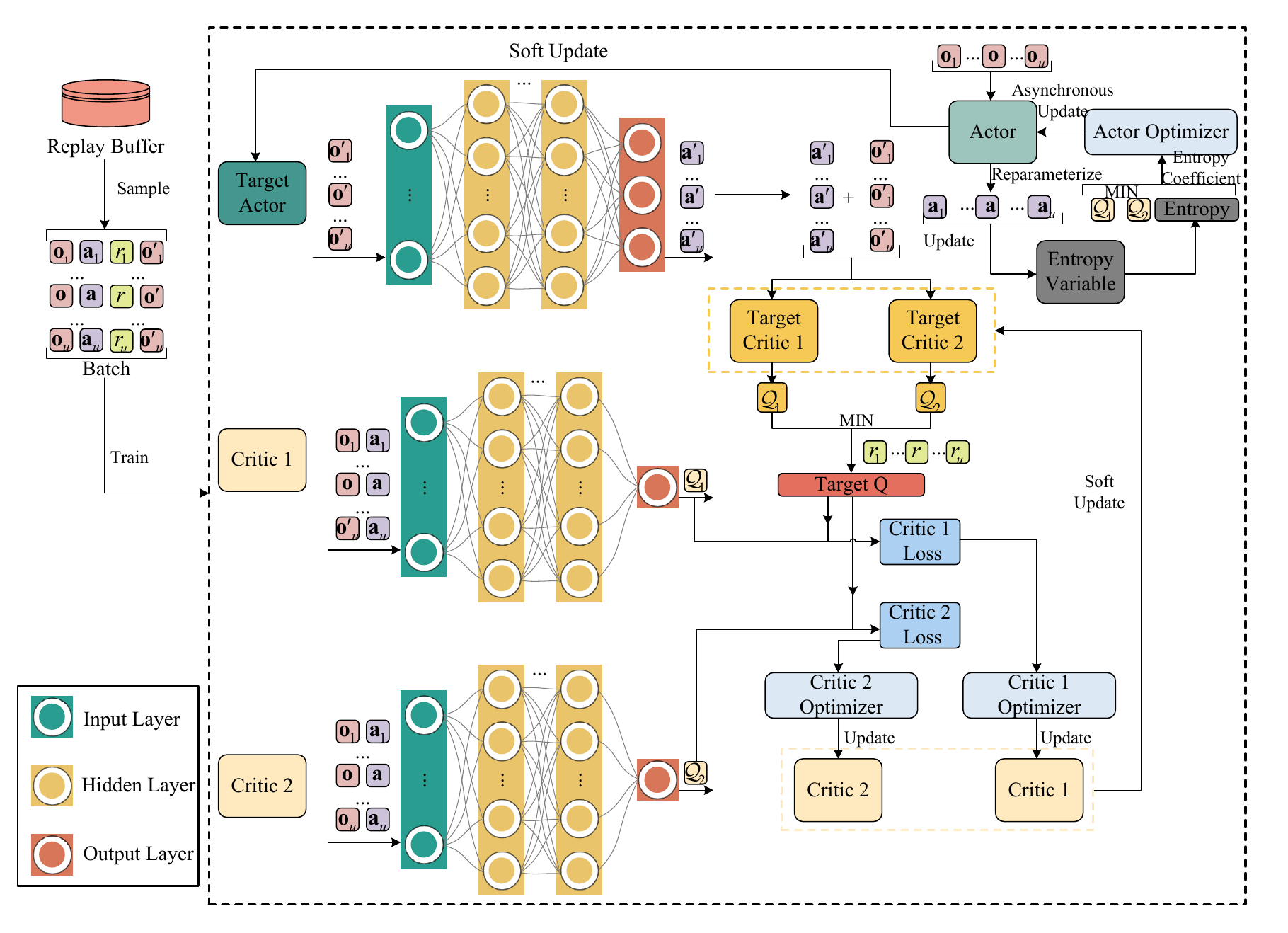}
	\caption{Training workflow of the MATSAC neural network}
	\label{fig04}
\end{figure*}
\begin{equation}
	\begin{split}
		\mathcal{L}_{\mathrm{critic}}^{(u,j)}
		&= \mathbb{E}_{(\mathbf{z},\mathbf{a},r_u,\mathbf{z}') \sim \mathcal{D}} \Big[ \\
		&\quad \frac{1}{2} \big( \mathcal{Q}_{\phi_{uj}}(\mathbf{z},\mathbf{a}) - y_u \big)^2
		\Big], \quad j=1,2
	\end{split}
	\label{eq25}
\end{equation}
where the target value $y_u$ is given by
\begin{equation}
	\begin{split}
		y_u &= r_u
		+ \gamma \, \mathbb{E}_{\mathbf{a}' \sim \pi} \Big[
		\min_{j=1,2} \mathcal{Q}_{\bar{\phi}_{uj}}(\mathbf{z}', \mathbf{a}') \\
		&\quad - \zeta \, \log \pi_{\theta_u}(\mathbf{a}_u'|\mathbf{o}_u')
		\Big],
	\end{split}
	\label{eq26}
\end{equation}
where $\bar{\phi}_{uj}$ denotes the target network parameters, $\zeta$ is the entropy coefficient, and $\pi_{\theta_u}$ is the policy of UAV $u$. The tuple $(\mathbf{z}, \mathbf{a}, r_u, \mathbf{z}')$ is sampled from the experience replay buffer $\mathcal{D}$.
The policy $\pi_{\theta_u}$ is updated using an entropy-regularized policy gradient by minimizing
\begin{equation}
	\begin{split}
		\mathcal{L}_{\mathrm{actor}}^{(u)}
		&= \mathbb{E}_{\mathbf{o}_u \sim \mathcal{D}} \Big[
		\zeta \, \log \pi_{\theta_u}(\mathbf{a}_u|\mathbf{o}_u) \\
		&\quad - \min_{j=1,2} \mathcal{Q}_{\phi_{uj}}(\mathbf{z}, \mathbf{a})
		\Big]
	\end{split}
	\label{eq27}
\end{equation}
where the action $\mathbf{a}_u = f_{\theta_u}(\mathbf{o}_u, \epsilon_u)$ is generated through reparameterization with $\epsilon_u \sim \mathcal{N}(0,1)$. The entropy coefficient $\zeta$ is learnable and optimized by
\begin{equation}
	\mathcal{L}_{\zeta}
	=
	\mathbb{E}_{\mathbf{a}_u\sim\pi_{\theta_u}}
	\left[
	-\zeta
	\left(
	\log \pi_{\theta_u}(\mathbf{a}_u|\mathbf{o}_u)
	+
	\bar{\xi}
	\right)
	\right],
	\label{eq28}
\end{equation}
where $\bar{\xi}$ denotes the target policy entropy. Minimizing $\mathcal{L}_{\zeta}$ allows $\zeta$ to adapt automatically, encouraging exploration in early training and gradually converging to a more deterministic policy. The training procedure for a single UAV is illustrated in Fig.~\ref{fig04}.

To further improve training stability, asynchronous updates are adopted in MATSAC, where the critic networks are updated at every step, whereas the actor networks are updated only after every $I_{\mathrm{actor}}$ critic updates \cite{38}. Both critic and actor target networks are updated using a soft update rule in which
\begin{equation}
	\bar{\phi}_{u,j} \gets \delta_\phi \phi_{u,j} + (1-\delta_\phi) \bar{\phi}_{u,j}, \quad j=1,2
	\label{eq33}
\end{equation}
\begin{equation}
	\bar{\theta}_u \gets \delta_\theta \theta_u + (1-\delta_\theta) \bar{\theta}_u,
	\label{eq34}
\end{equation}
where $\delta_\phi$ and $\delta_\theta$ are small update rates. In MATSAC framework, BCD-ADPG handles communication resource optimization within MATSAC’s environment transition. After MATSAC selects motion and offloading actions, the environment updates UAV positions, runs BCD-ADPG, and processes tasks to obtain the reward and next observations. These transitions are stored in the replay buffer for training. The complete procedure is summarized in Algorithm~\ref{alg05}.
\subsection{Algorithm Complexity Analysis}
The main cost of BCD-ADPG comes from association--spectrum search and distributed power updates. Each device considers at most $|\mathcal{F}|+|\mathcal{U}|$ candidates per scan, giving at most $|\mathcal{N}|(|\mathcal{F}|+|\mathcal{U}|)$ network-wide evaluations; each evaluation involves co-channel interference, feasibility checks, and weighted-rate calculations, with cost depending on the number of co-channel devices. ADPG updates each device's power independently via a closed-form best response once interference information is available. Directly summing co-channel interference yields a worst-case per-device complexity of $\mathcal{O}(|\mathcal{N}|)$ per round and an aggregate cost of $\mathcal{O}(|\mathcal{N}|^2)$, with fewer co-channel neighbors reducing the local cost; these costs accumulate over the respective iteration counts. For MATSAC, with fixed network depth and hidden-layer widths, LOIM maintains a fixed number of state variables per GMD and requires $\mathcal{O}(|\mathcal{N}|)$ belief updates per UAV, while Actor inference costs $\mathcal{O}(|\mathcal{N}|+|\mathcal{U}|)$. During centralized training, each Critic takes all UAV observations and joint actions as input, with dimension $\mathcal{O}(|\mathcal{U}|(|\mathcal{N}|+|\mathcal{U}|))$; across all Actors and twin Critics, the aggregate network-update cost per training sample is $\mathcal{O}(|\mathcal{U}|^2(|\mathcal{N}|+|\mathcal{U}|))$, scaling linearly with batch size and the number of updates. During distributed execution, each UAV performs only local LOIM updates and Actor inference, and no Critic is required; thus, MATSAC's online decision complexity per UAV is $\mathcal{O}(|\mathcal{N}|+|\mathcal{U}|)$, while the overall online cost also includes BCD-ADPG communication optimization.
\section{Simulation Results}
The experiments were implemented in Python using PyCharm on Windows, with Anaconda for environment management and PyTorch 1.13. Simulations were run on a workstation equipped with an NVIDIA RTX 4080 Super GPU, a 16-core CPU, and 16 GB of RAM.
\begin{table}[ht]
	\centering
	\caption{Simulation Parameters of System}
	\label{tab:env_parameters}
	
	\renewcommand{\arraystretch}{1.15}
	\setlength{\tabcolsep}{4pt}
	
	\begin{tabularx}{\linewidth}{%
			>{\raggedright\arraybackslash}X
			>{\centering\arraybackslash}c
			>{\centering\arraybackslash}c
		}
		
		\toprule
		\textbf{Parameter} & \textbf{Symbol} & \textbf{Value} \\
		\midrule
		
		Reference Channel Gain & $\beta_0$ & $-40\,\mathrm{dB}$ \\
		UAV Comm. Range & $C^{\mathrm{comm}}_u$ & $200\,\mathrm{m}$ \\
		Computation Capacity & $(f_u, f_m)$ & $(2, 50)\,\mathrm{GHz}$ \\
		Interference Penalty & $\alpha$ & $0.2$ \\
		Map Size & $\mathcal{L}$ & $(500, 500, 80)\,\mathrm{m}$ \\
		Max Speed of UAV & $v_u^{\max}$ & $35\,\mathrm{m/s}$ \\
		Number of Frequency & $|\mathcal{F}|$ & $5$ \\
		Number of GMDs & $|\mathcal{N}|$ & $20$ \\
		Number of Remote Server & $|\mathcal{M}|$ & $2$ \\
		Number of UAVs & $|\mathcal{U}|$ & $2$ \\
		Path-loss Exponent & $\alpha_g$ & $2.7$ \\
		Power Range of GMD & $(p_n^{\min}, p_n^{\max})$ & $0$--$0.5\,\mathrm{W}$ \\
		Task Model & $(\omega_n, D^{\max}_n, \lambda_n)$ & $(0.2\,\mathrm{Mb}, 1\,\mathrm{Mb}, 1)$ \\
		Time Slot & $(\tau, \Delta \tau_\mathrm{fly}, \Delta \tau_\mathrm{collect})$ & $(0.2, 1, 0.2)\,\mathrm{s}$ \\
		Total Bandwidth & $B$ & $2\,\mathrm{MHz}$ \\
		Total Time & $\mathcal{T}$ & $80\,\mathrm{s}$ \\
		
		\bottomrule
	\end{tabularx}
\end{table}
This section presents the performance evaluation of the proposed framework. For Subproblem~1, topology--spectrum--power allocation schemes are compared and the performance bounds of the proposed power game are verified. For Subproblem~2, the MATSAC algorithm is compared with benchmark methods, and the contributions of its key design components are analyzed.
All experiments are conducted on the NU-LAGIN model described in Section~II, with the corresponding simulation parameters given in Table~\ref{tab:env_parameters}.

Subproblem~1 is first evaluated through six schemes that are defined by two design dimensions, the topology--spectrum search strategy and the inclusion of ADPG-based power adaptation. Three topology--spectrum search strategies are considered, including greedy allocation (GrA), random search (RS), and block coordinate descent (BCD). Evaluating each strategy with and without ADPG-based power adaptation yields six schemes, namely GrA, GrA-ADPG, RS, RS-ADPG, BCD, and BCD-ADPG (proposed). These schemes span different levels of optimization complexity, ranging from simple heuristics to structured alternating optimization.

\begin{figure*}[!t]
	\centering
	\includegraphics[width=0.8\textwidth]{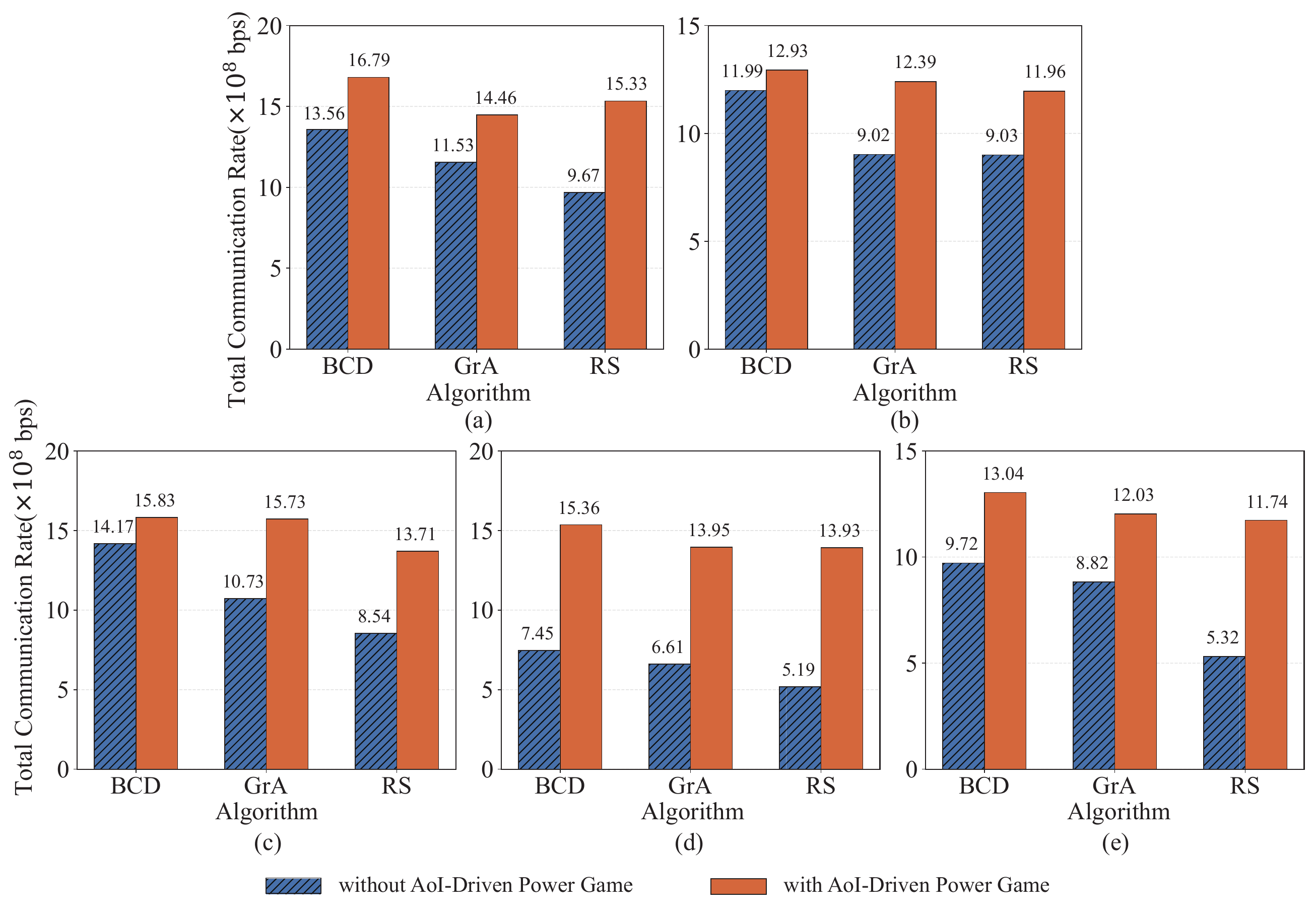}
	\caption{Communication resource allocation results. Subfigures (a)--(c) show the total communication rate under different random seeds with \texorpdfstring{$|\mathcal{N}|=20$}{N=20}. Subfigures (d) and (e) present the results for \texorpdfstring{$|\mathcal{N}|=30$}{N=30} and \texorpdfstring{$|\mathcal{N}|=40$}{N=40}, respectively, with seed 42.}
	\label{power_game}
\end{figure*}
\begin{figure*}[!t]
	\centering
	\includegraphics[width=0.8\textwidth]{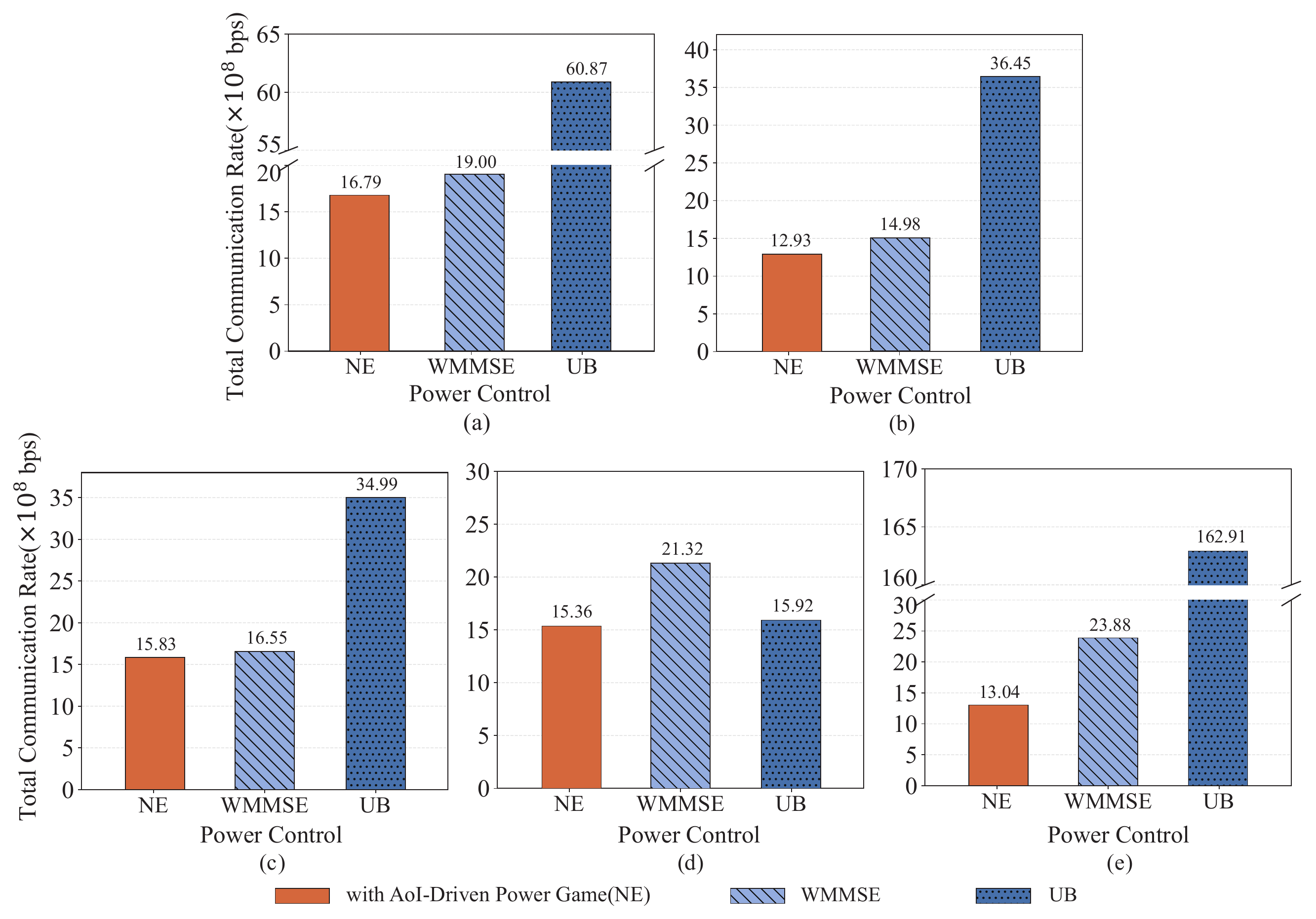}
	\caption{Experimental results on performance limits. Subfigures (a)--(c) illustrate the three-level performance comparison among the Nash equilibrium (NE), WMMSE solution, and analytical upper bound (UB) for the proposed power game under different random seeds with \texorpdfstring{$\lvert\mathcal{N}\rvert=20$}{N=20}. Subfigures (d) and (e) present the results for \texorpdfstring{$\lvert\mathcal{N}\rvert=30$}{N=30} and \texorpdfstring{$\lvert\mathcal{N}\rvert=40$}{N=40}, respectively, with seed 42.}
	\label{power_game_2}
\end{figure*}
\begin{figure*}[t]
	\centering
	\includegraphics[width=\textwidth]{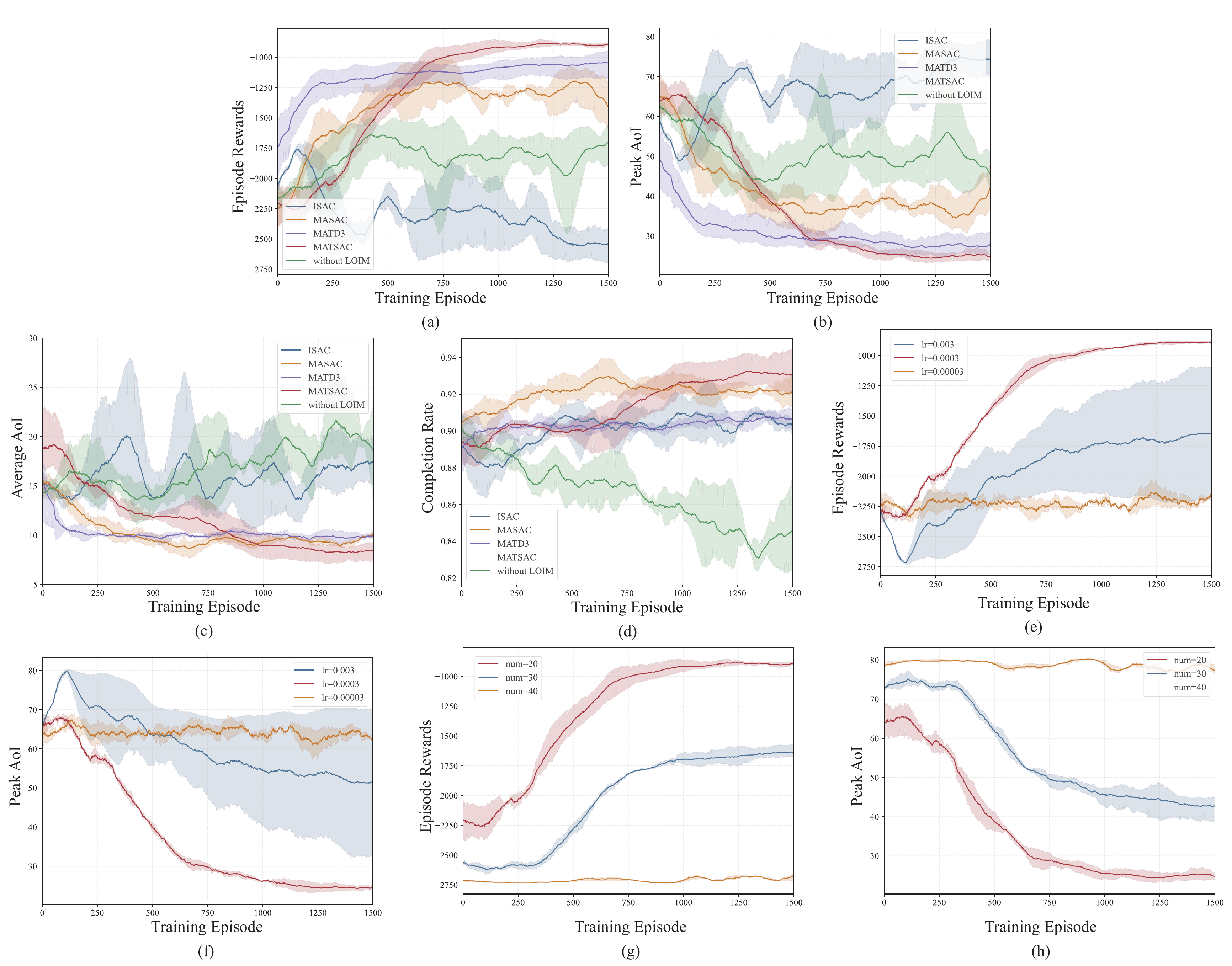}
	\caption{Performance evaluation of MATSAC for PAoI minimization under different algorithms, learning rates, and network scales. Subfigures (a)--(d) show the episode reward, PAoI, average AoI, and packet completion ratio under different algorithms, respectively. Subfigures (e)--(f) show the episode reward and PAoI under different learning rates, respectively. Subfigures (g)--(h) show the episode reward and PAoI under different numbers of GMDs, respectively.}
	\label{fig:combined_result}
\end{figure*}

Figures~\ref{power_game}(a)--(c) depict the total communication rate for $|\mathcal{N}|=20$ under three random seeds (42, 52, and 62). Figures~\ref{power_game}(d) and (e) show the results for $|\mathcal{N}|=30$ and $|\mathcal{N}|=40$, respectively, using seed 42. These results illustrate how the different optimization strategies perform under the NU-LAGIN.
The results indicate that the ADPG mechanism improves the total communication rate across different network states and scales. As shown in Fig.~\ref{power_game}(a)--(c), incorporating ADPG improves the performance of all baseline strategies, with the largest gain observed for GrA-ADPG. Power adaptation balances transmit power among GMDs, reducing interference and increasing the total communication rate, which lowers transmission delay and enhances information freshness.
As the network size increases, the overall communication performance decreases, as shown in Fig.~\ref{power_game}(d) and (e), primarily due to intensified interference, resource competition, and increasingly uneven distribution of communication and computing resources among GMDs. Despite this, BCD-ADPG maintains the highest communication rate across all configurations, with its advantage becoming more pronounced as the number of GMDs grows. This gain is likely due to the joint operation of BCD and ADPG. By decomposing the coupled topology--spectrum--power optimization and continuously adapting transmit power during the search process, the proposed framework is less likely to become trapped in poor local optima caused by non-uniform interference.

Having evaluated BCD-ADPG at the system level, we next analyze the NE of the ADPG component using the bound-verification framework introduced in Section~III-B. In each BCD iteration, the ADPG power control module is replaced with either the centralized WMMSE solution or the interference-free upper bound (UB). We consider two experimental settings. The first fixes the network size at $|\mathcal{N}|=20$ and evaluates three random seeds (42, 52, and 62). The second fixes the random seed at 42 while varying $|\mathcal{N}|$ from 20 to 40. The results are presented in Fig.~\ref{power_game_2}(a)--(e).
The gap between NE and both benchmarks increases with network size. For $|\mathcal{N}|=20$, NE achieves 88\%--96\% of the WMMSE performance across different seeds, whereas UB exceeds NE by a factor of 2.2--3.6. When $|\mathcal{N}|$ increases to 40, the NE performance drops to approximately 55\% of WMMSE, while the UB to NE ratio rises to 12.5. Since UB removes only co-channel interference while preserving the topology, spectrum, and power constraints, the widening UB to NE gap suggests that interference plays an increasingly important role as the network grows. The widening NE–WMMSE gap suggests that stronger interference coupling may limit distributed power updates. In the tested scenarios with 20 GMDs, ADPG approaches centralized performance using only local information, but the gap widens substantially at 40 GMDs. These results reveal ADPG’s limitations in dense networks, so its applicability should be assessed by GMD count, spectrum resources, and device distribution.

We now consider Subproblem~2, where BCD-ADPG provides the communication configuration within each MATSAC environment step. For a fixed packet size, higher link rates reduce transmission delays and, with other delays unchanged, shorten end-to-end task completion times. This can support more timely updates and lower PAoI, with the resulting freshness improvement reflected in MATSAC’s reward. MATSAC is evaluated against four baselines: multi-agent twin delayed deep deterministic policy gradient (MATD3)~\cite{38}, which uses twin critics with delayed updates; MASAC~\cite{40}, a multi-agent SAC with a single critic; ISAC~\cite{41}, an independent SAC without cooperation; and MATSAC without LOIM. The hyperparameters for MATSAC are summarized in Table~\ref{tab:rl_parameters}.
\begin{table}[ht]
	\centering
	\caption{Hyperparameters of MATSAC}
	\begin{tabular}{lcc}
		\hline
		\textbf{Parameter} & \textbf{Symbol} & \textbf{Value} \\ \hline
		Activation Function & -- & GELU \\
		Actor Network & -- & (256, 256, 256, 3) \\
		Actor Update Interval & $I_{\mathrm{actor}}$ & 2 \\
		Batch Size & -- & 256 \\
		Critic Network & -- & (256, 256, 256, 1) \\
		Discount Factor & $\gamma$ & 0.97 \\
		Learning Rate (Actor, Critic, Entropy) & -- & $3\times10^{-4}$ \\
		Maximum Training Episodes & -- & 1500 \\
		Iterations of BCD-ADPG & $I_{\text{max}}$ & 3 \\
		Replay Buffer Size & $\mathcal{D}$ & $10^5$ \\
		Soft Update Coefficient & $\delta_{\phi}, \delta_{\theta}$ & 0.005 \\
		\hline
	\end{tabular}
	\label{tab:rl_parameters}
\end{table}

All algorithms are trained for 1500 episodes with three random seeds, and the results are shown in Fig.~\ref{fig:combined_result}. MATSAC achieves the highest reward and the lowest PAoI in Fig.~\ref{fig:combined_result}(a) and (b). After convergence, MATSAC obtains a reward of about $-900$ and a PAoI of 25~s. MATD3 reaches about $-1100$ and 28~s, MASAC reaches about $-1250$ and 40~s, and ISAC settles at about $-1750$ and 75~s. MATSAC also has smaller training variations, which indicates more stable convergence. Without LOIM, both the reward and PAoI degrade, showing that the observation inference module improves performance beyond the twin-critic design.
These results reflect how the algorithms handle observation asymmetry in non-uniform low-altitude networks, where each UAV observes a limited portion of the network determined by its position relative to unevenly distributed devices. The performance differences arise from exploration, inter-agent coordination, and value estimation under partial observability. MATSAC and MASAC use entropy regularization, which encourages broader exploration during early training, whereas MATD3 relies on action noise, which is less effective in high-dimensional continuous action spaces. Coordination among agents is enabled in MATSAC, MATD3, and MASAC through centralized training with decentralized execution, while ISAC trains each agent independently, leading to slower convergence and higher variance. Value estimation under partial observability also affects performance. LOIM extends the available observations by reconstructing missing global state from historical data, reducing information loss caused by uneven device distribution. When only a single critic is used, these errors can propagate through the value function and lead to unstable training, which is evident from the larger fluctuations exhibited by MASAC after convergence.  In contrast,  MATSAC and MATD3 employ twin critics that alleviate overestimation bias and provide more reliable value estimates, resulting in more stable policy updates when LOIM-generated observations are incorporated.

Although PAoI is the main metric in this study, average AoI, defined as $\frac{1}{|\mathcal{N}|}\sum \Delta_n$, and packet completion ratio (PCR) are also shown in Fig.~\ref{fig:combined_result}(c) and (d). The trends across all three metrics are consistent. MATSAC achieves average AoI and PCR similar to MATD3, while removing LOIM reduces PCR and increases variability. Average AoI stays below 10~s, whereas PAoI is around 25~s. This gap reflects an important feature of non-uniform low-altitude networks: a small number of devices can experience much higher information staleness than the network average. As a result, average AoI may hide worst-case delays that are critical for reliability in time-sensitive applications, whereas PAoI captures these extreme cases directly.

Fig.~\ref{fig:combined_result}(e) and Fig.~\ref{fig:combined_result}(f) show the convergence behavior of MATSAC under different learning rates. A learning rate of $0.0003$ achieves a good balance between convergence speed and stability, reaching near-optimal performance with relatively small variance. In contrast, a smaller learning rate slows convergence. With $\mathrm{lr}=0.00003$, the updates are limited, resulting in delayed convergence and slow policy improvement. A larger learning rate accelerates early learning but introduces instability. With $\mathrm{lr}=0.003$, the algorithm eventually reaches a similar final performance, but the fluctuations are much larger. This behavior is caused by unstable policy updates during entropy-driven exploration, and the effect becomes more pronounced at higher learning rates.

Fig.~\ref{fig:combined_result}(g) and (h) show performance under increasing GMD counts with fixed total resources. As $|\mathcal{N}|$ grows from 20 to 30, PAoI rises from 25~s to 43~s; at $|\mathcal{N}|=40$, it reaches 78~s, indicating sharp degradation due to intensified contention for communication and computation resources. In relatively sparse networks, MATSAC effectively coordinates UAV trajectories and scheduling to maintain low PAoI. As network density increases, communication and computation resources are shared among more devices. In non-uniform low-altitude networks, this leads to uneven resource availability and localized contention, which prolongs queueing delays and delays updates for some devices.
With the UAV count, bandwidth, and computing resources fixed, doubling the number of GMDs raises PAoI to approximately 3.1 times its original value. This indicates limited scalability under growing load. As device density increases, greater resource contention can prolong queueing delays and make timely updates harder to maintain. Supporting larger networks therefore requires attention to both resource scheduling and service capacity. Future work will investigate resource demand prediction and dynamic resource allocation in denser NU-LAGINs.

\section{Conclusion}
This work investigated PAoI minimization in non-uniform low-altitude multi-UAV networks, where coupled communication, computation, association, and information freshness dynamics can lead to severe local staleness. To address this problem, an alternating optimization framework was developed by combining BCD-ADPG for communication resource allocation with MATSAC and a local observation inference mechanism for computation scheduling. Simulation results show that the proposed framework consistently achieves lower system PAoI than the baseline methods. The performance bound analysis identifies interference as the primary bottleneck in non-uniform deployments, while the gap between average and PAoI highlights the limitations of average metrics in characterizing information freshness.
Performance degradation is observed at high GMD densities, where limited per-device resources become the main constraint. Future work will investigate resource demand prediction and adaptive resource allocation to further improve information freshness in large-scale NU-LAGINs.

\hyphenation{op-tical net-works semi-conduc-tor IEEE-Xplore}

\appendices
\section{Analysis of AoI-Weighted Surrogate Objective}
\label{analysis}
\begin{figure}[ht]
	\centering
	\includegraphics[width=1.0\columnwidth]{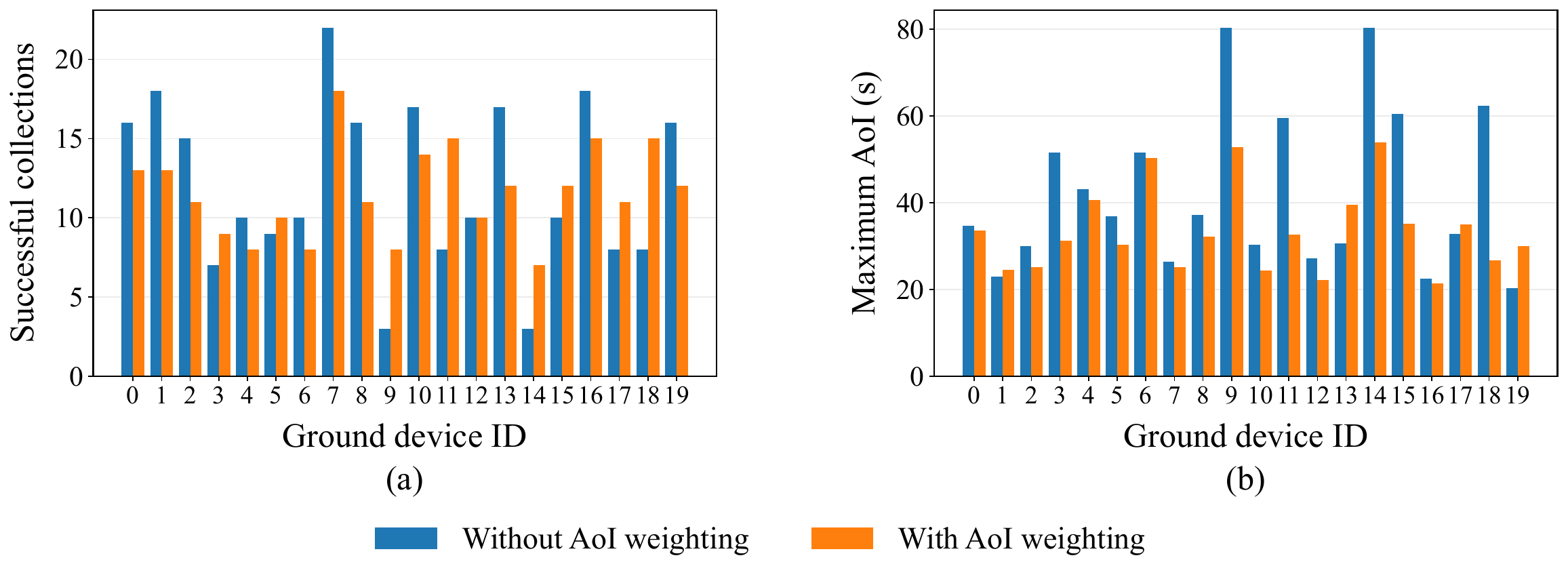}
	\caption{Comparison of BCD-ADPG with and without AoI weighting: (a) successful collections; (b) maximum AoI.}
	\label{fig01}
\end{figure}

To evaluate the effect of the surrogate objective in Eq.(17), we compare BCD-ADPG with and without AoI weighting using the same replayed channel and UAV trajectory data. Fig.~\ref{fig01} presents the number of successful collections and the maximum AoI over the observation period for each GMD.

Without AoI weighting, GMDs differ substantially in collection opportunities and freshness, especially devices 9 and 14. Their few processed packets were generated at the initial time, while later packets cannot be uploaded promptly; thus their timestamps remain stale and their maximum AoI approaches the simulation duration. Under $\Delta_{\text{peak}} = \max_{1 \le k \le K} \max_{n \in \mathcal{N}} \Delta_n^k$, a few such devices can dominate the system metric and become freshness bottlenecks.

With AoI weighting, allocation prioritizes devices by current freshness. Devices 9 and 14 are successfully collected more often, and the maximum AoI drops from about 80 s to 54 s, avoiding the extreme values without weighting. This indicates service redistribution toward freshness bottlenecks, so the AoI-weighted surrogate guides communication optimization toward long-stale devices and alleviates the maximum-AoI bottleneck.

\section{Proof of Theorem 1}
\label{proof:existence}

According to Glicksberg's theorem, if a game satisfies: 1) its strategy space is a non-empty, compact, and convex set, and 2) each player's utility function is continuous with respect to its own strategy and quasi-concave, then the game has at least one Nash equilibrium.

1) Each GMD's strategy space is a closed interval $[p_n^{\min}, p_n^{\max}]$, forming a non-empty convex set. Therefore, the joint strategy space $\prod_{n\in\mathcal{N}}[p_n^{\min},p_n^{\max}]$ is compact and convex.

2) Since $I_n^{\mathrm{cost}}$ is linear in $p_n$ and $\eta_nR_{n,u}$ is continuous, the utility function $\mu_n$ is continuous. By computing the first and second derivatives of $\mu_n$ with respect to $p_n$, we verify its concavity:
\begin{equation}
	\frac{\partial\mu_{n}}{\partial p_{n}}
	=\frac{\eta_{n}B_{f}}{\ln2}\cdot\frac{g_{n,u}}{I_{n}+\sigma^{2}+p_{n}g_{n,u}}-\alpha C_n,
\end{equation}
\begin{equation}
	\frac{\partial^{2}\mu_{n}}{\partial p_{n}^{2}}
	=-\frac{\eta_nB_f(g_{n,u})^2}{\ln2\cdot(I_{n}+\sigma^2+p_ng_{n,u})^2} \le 0.
\end{equation}
Therefore, all requirements of Glicksberg's theorem are satisfied, and the game admits at least one Nash equilibrium.

\section{Proof of Theorem 2}
\label{proof:uniqueness}

According to the Banach fixed-point theorem, if a game satisfies: 1) its strategy space is complete, and 2) the best-response mapping is a contraction, then the game has a unique pure-strategy Nash equilibrium.

1) Since each GMD's strategy space is a closed interval $[p_n^{\min}, p_n^{\max}]$, which forms a complete metric space over $\mathbb{R}$, the joint strategy space $\prod_{n\in\mathcal{N}}[p_n^{\min},p_n^{\max}]$ is also complete.

2) The best-response function of each GMD $n$ is:
\begin{equation}
	\begin{aligned}
		p_n^* = T_n(\mathbf{p}_{-n}) = \Bigg[ & \frac{B_f \eta_n}{\alpha \ln 2 \cdot C_n} \\
		& - \frac{I_n(\mathbf{p}_{-n}) + \sigma^2}{g_{n,u}} \Bigg]_{p_n^{\min}}^{p_n^{\max}}.
	\end{aligned}
\end{equation}
The partial derivative with respect to $p_i\ (i \neq n)$ is:
\begin{align}
	\frac{\partial T_n}{\partial p_i} &= -\frac{1}{g_{n,u}} \frac{\partial I_n(\mathbf{p}_{-n})}{\partial p_i}, \\
	\frac{\partial I_n}{\partial p_i} &= 
	\begin{cases} 
		g_{i,u}, & i \in \mathcal{N}_n^{\mathrm{intra}} \cup \mathcal{N}_{u^{\prime},f}, \\
		0, & \text{otherwise}.
	\end{cases}
\end{align}
Thus, the Jacobian satisfies $|J_{ni}| = g_{i,u}/g_{n,u}$ for $i\in\mathcal{N}_n^\mathrm{intra}\cup\mathcal{N}_{u^{\prime},f}$, and $0$ otherwise. Using the infinity norm:
\begin{equation}
	\|\mathbf{t}(\mathbf{p}) - \mathbf{t}(\mathbf{p}')\|_\infty
	\le \max_n \sum_{\substack{i \in \mathcal{N}_n^{\mathrm{intra}} \\ \cup\, \mathcal{N}_{u^{\prime},f}}}
	\frac{g_{i,u}}{g_{n,u}}
	\|\mathbf{p} - \mathbf{p}'\|_\infty.
\end{equation}
When the implicit admission control condition
$\sum_{i\in\mathcal{N}_n^\mathrm{intra}\cup\mathcal{N}_{u^{\prime},f}} g_{i,u} \leq \kappa g_{n,u}$, $\kappa < 1$
holds, the best-response mapping is a contraction:
\begin{equation}
	\|\mathbf{t}(\mathbf{p}) - \mathbf{t}(\mathbf{p}')\|_\infty \le \kappa \|\mathbf{p} - \mathbf{p}'\|_\infty.
\end{equation}
Therefore, the game admits a unique pure-strategy Nash equilibrium.

\section{WMMSE Power Control Benchmark}
\label{app:wmmse}

This appendix describes the centralized WMMSE power control method under fixed topology association and subchannel allocation \(({\mathbf{s}},{\mathbf{w}})\). The resulting solution is used as a centralized numerical benchmark. For fixed \(\mathbf{s},\mathbf{w}\), the received signal at the UAV after SIC decoding for GMD \(n\) is
\begin{equation}
	\begin{split}
		y_n = &\sqrt{p_n g_{n,u}}\,x_n + \sum_{i\in\mathcal{N}_n^{\mathrm{intra}}} \sqrt{p_i g_{i,u}}\,x_i \\
		&+ \sum_{u^{\prime}\in\mathcal{U}\setminus\{u\}} \sum_{j\in\mathcal{N}_{u^{\prime},f}} \sqrt{p_j g_{j,u}}\,x_j + n_0,
	\end{split}
	\label{eq:app_signal}
\end{equation}
where \(x_n,x_i,x_j\) are unit-power transmitted symbols, and \(n_0\sim\mathcal{CN}(0,\sigma^2)\) is additive white Gaussian noise. Let \(r_n\) be the linear receive filter for GMD \(n\). The mean squared error of the estimate \(\hat{x}_n=r_ny_n\) is
\begin{equation}
	\begin{aligned}
		e_n &= \mathbb{E}\bigl[ |\hat{x}_n - x_n|^2 \bigr] \nonumber = \mathbb{E}\bigl[ |r_n y_n - x_n|^2 \bigr] \nonumber \\
		&= \mathbb{E}\Bigl[ \bigl| r_n\bigl(\sqrt{p_n g_{n,u}}\, x_n + z_n\bigr) - x_n \bigr|^2 \Bigr],
	\end{aligned}
\end{equation}
where \(z_n\) is the interference-plus-noise term, \(\mathbb{E}[|z_n|^2] = \sigma^2 + I_n(\mathbf{p})\), and \(z_n\) is independent of \(x_n\). Expanding the squared term gives
\begin{equation}
	\begin{aligned}
		e_n &= \mathbb{E}\left[\left|(r_n\sqrt{p_n g_{n,u}} - 1)x_n + r_n z_n\right|^2\right] \\
		&= (r_n\sqrt{p_n g_{n,u}} - 1)^2 \underbrace{\mathbb{E}[|x_n|^2]}_{=1} + r_n^2 \underbrace{\mathbb{E}[|z_n|^2]}_{=\sigma^2 + I_n} \\
		&= r_n^2\bigl(\sigma^2 + I_n(\mathbf{p}) + p_n g_{n,u}\bigr) - 2r_n\sqrt{p_n g_{n,u}} + 1.
	\end{aligned}
\end{equation}
Setting \(\partial e_n/\partial r_n=0\) gives the optimal receive filter
\begin{equation}
	r_n^*=\frac{\sqrt{p_ng_{n,u}}}{\sigma^2+I_n+p_ng_{n,u}},
	\label{rn}
\end{equation}
and the corresponding minimum MSE is
\begin{equation}
	e_n^{\min}=\frac{1}{1+\mathrm{SINR}_n},
\end{equation}
where \(\mathrm{SINR}_n= \frac{p_ng_{n,u}}{\sigma^2+I_n(\mathbf{p})}\) is the signal-to-interference-plus-noise ratio of GMD \(n\). The rate-MSE relation is therefore
\begin{equation}
	R_{n,u} = B_f\log_2(1+\mathrm{SINR}_n)
	= -B_f\log_2 e_n^{\min}.
	\label{eq:app_rate_mse}
\end{equation}
Maximizing the original objective is then equivalent to minimizing \(\sum_n\frac{\eta_nB_f}{\ln2}\ln(e_n^{\min})\). Introduce an MSE weight variable \(w_n>0\). For any \(e_n > 0\) and \(w_n > 0\), the inequality \(\ln(e_n)\leq w_ne_n-\ln w_n-1\) holds with equality if and only if \(w_n=1/e_n\). Since the constant term \(-1\) does not affect the optimization, we use \(w_ne_n-\ln w_n\) as a surrogate for \(\ln(e_n)\), leading to
\begin{equation}
	\mathcal{J}(\mathbf{p},\mathbf{r},\mathbf{w})
	= \sum_{n\in\mathcal{N}}
	\frac{\eta_n B_f}{\ln 2}
	(w_ne_n-\ln w_n).
	\label{eq:app_wmmse}
\end{equation}
For fixed \(\mathbf{p}\), the optimal receive filter \(r_n^*\) is given by \eqref{rn}, and the optimal MSE weight \(w_n^*\) is
\begin{equation}
	w_n^*=\frac{1}{e_n}.
	\label{wn}
\end{equation}
Substituting these updates into \eqref{eq:app_wmmse} shows that minimizing \(\mathcal{J}\) is equivalent to maximizing the original weighted sum rate:
\begin{equation}
	\operatorname*{min}_{\mathbf{p},\mathbf{r},\mathbf{w}}\mathcal{J}\Longleftrightarrow\operatorname*{max}_{\mathbf{p}}\sum_{n}\eta_{n}R_{n,u}.
\end{equation}
The variables \(\{\mathbf{r},\mathbf{w},\mathbf{p}\}\) are updated alternately. Given fixed \(\mathbf{w},\mathbf{p}\), the receive filter is updated as \eqref{rn}.
Given fixed \(\mathbf{r},\mathbf{p}\), the MSE weight is updated as \eqref{wn}
Given fixed \(\mathbf{r},\mathbf{w}\), substituting the expanded expression of \(e_n\) into the objective gives the following power update problem:
\begin{equation}
	\min_{\mathbf{p}\in\mathcal{P}_p}
	\sum_n(A_np_n-B_n\sqrt{p_n})+\sum_n\frac{\eta_nB_f}{\ln2}w_n(r_n^2\sigma^2+1).
\end{equation}
The term \(\sum_n\frac{\eta_nB_f}{\ln2}w_n(r_n^2\sigma^2+1)\) is independent of \(\mathbf{p}\) and can be omitted. The coefficients \(A_n\) and \(B_n\) are
\begin{equation}
	\begin{split}
		A_n = &\frac{\eta_n B_f}{\ln 2} w_n r_n^2 g_{n,u}
		+ \sum_{\ell: n \in \mathcal{N}_\ell^{\mathrm{intra}}} 
		\frac{\eta_\ell B_f}{\ln 2} w_\ell r_\ell^2 g_{n,u}\\
		&+ \sum_{u^{\prime} \neq u} \sum_{m^{\prime} \in \mathcal{N}_{u^{\prime},f}} 
		\frac{\eta_{m^{\prime}} B_f}{\ln 2} w_{m^{\prime}} r_{m^{\prime}}^2 g_{n,u^{\prime}},
	\end{split}
	\label{eq:app_A}
\end{equation}

and
\begin{equation}
	B_n = \frac{2\eta_n B_f}{\ln 2}w_nr_n\sqrt{g_{n,u}}.
	\label{eq:app_B}
\end{equation}

Since $w_n, r_n, g_{n,u} > 0$, it follows that $B_n > 0$. The second derivative of the subfunction $A_n p_n - B_n \sqrt{p_n}$ with respect to $p_n$ is $\frac{B_n}{4} p_n^{-3/2} > 0$, implying that the subfunction is strictly convex for $p_n > 0$. Because the power variables are decoupled in this subproblem, it can be decomposed into independent one-dimensional convex problems. Solving the first-order condition \(A_n - \frac{B_n}{2 \sqrt{p_n}} = 0\) and projecting the solution onto the feasible interval yields
\begin{equation}
	p_n\leftarrow
	\left[\left(\frac{B_n}{2A_n}\right)^{\!2}
	\right]_{p_n^{\min}}^{p_n^{\max}},
	\quad\forall n.
	\label{eq:app_power_update}
\end{equation}

The WMMSE algorithm alternately updates $\mathbf{r}$, $\mathbf{w}$, and $\mathbf{p}$, with each step yielding a non-increasing objective value $\mathcal{J}$. Since the feasible power set $\mathcal{P}_p$ is compact and $\mathcal{J}$ is bounded below, the iterative procedure converges. According to standard WMMSE results, any accumulation point satisfies the KKT conditions of the original weighted sum-rate maximization problem. Because the problem is non-convex, however, global optimality cannot be guaranteed. In this work, WMMSE is therefore used solely as a centralized benchmark.

\bibliographystyle{IEEEtran}
\vfill

\bibliographystyle{IEEEtran}
\bibliography{mybibfile}

\begin{thebibliography}{}
\providecommand{\url}[1]{#1}
\csname url@samestyle\endcsname
\providecommand{\newblock}{\relax}
\providecommand{\bibinfo}[2]{#2}
\providecommand{\BIBentrySTDinterwordspacing}{\spaceskip=0pt\relax}
\providecommand{\BIBentryALTinterwordstretchfactor}{4}
\providecommand{\BIBentryALTinterwordspacing}{\spaceskip=\fontdimen2\font plus
\BIBentryALTinterwordstretchfactor\fontdimen3\font minus
  \fontdimen4\font\relax}
\providecommand{\BIBforeignlanguage}[2]{{%
\expandafter\ifx\csname l@#1\endcsname\relax
\typeout{** WARNING: IEEEtran.bst: No hyphenation pattern has been}%
\typeout{** loaded for the language `#1'. Using the pattern for}%
\typeout{** the default language instead.}%
\else
\language=\csname l@#1\endcsname
\fi
#2}}
\providecommand{\BIBdecl}{\relax}
\BIBdecl

\end{thebibliography}


\begin{thebibliography}{10}
\providecommand{\url}[1]{#1}
\csname url@samestyle\endcsname
\providecommand{\newblock}{\relax}
\providecommand{\bibinfo}[2]{#2}
\providecommand{\BIBentrySTDinterwordspacing}{\spaceskip=0pt\relax}
\providecommand{\BIBentryALTinterwordstretchfactor}{4}
\providecommand{\BIBentryALTinterwordspacing}{\spaceskip=\fontdimen2\font plus
\BIBentryALTinterwordstretchfactor\fontdimen3\font minus
  \fontdimen4\font\relax}
\providecommand{\BIBforeignlanguage}[2]{{%
\expandafter\ifx\csname l@#1\endcsname\relax
\typeout{** WARNING: IEEEtran.bst: No hyphenation pattern has been}%
\typeout{** loaded for the language `#1'. Using the pattern for}%
\typeout{** the default language instead.}%
\else
\language=\csname l@#1\endcsname
\fi
#2}}
\providecommand{\BIBdecl}{\relax}
\BIBdecl

\bibitem{1}
J.~Liu, Y.~Shi, Z.~M. Fadlullah, and N.~Kato, ``Space-air-ground integrated
  network: A survey,'' \emph{IEEE Communications Surveys \& Tutorials},
  vol.~20, no.~4, pp. 2714--2741, 2018.

\bibitem{2}
Y.~Xiao, Z.~Ye, M.~Wu, H.~Li, M.~Xiao, M.-S. Alouini, A.~Al-Hourani, and
  S.~Cioni, ``Space-air-ground integrated wireless networks for 6g: Basics, key
  technologies, and future trends,'' \emph{IEEE Journal on Selected Areas in
  Communications}, vol.~42, no.~12, pp. 3327--3354, 2024.

\bibitem{6}
P.~McEnroe, S.~Wang, and M.~Liyanage, ``A survey on the convergence of edge
  computing and ai for uavs: Opportunities and challenges,'' \emph{IEEE
  Internet of Things Journal}, vol.~9, no.~17, pp. 15\,435--15\,459, 2022.

\bibitem{7}
Q.~Liu, R.~Liu, and C.~Xu, ``Prospective uav-assisted positioning architecture
  and technologies for 6g network edge,'' \emph{IEEE Network}, vol.~39, no.~2,
  pp. 61--68, 2025.

\bibitem{ning2023mobile}
Z.~Ning, H.~Hu, X.~Wang, L.~Guo, S.~Guo, G.~Wang, and X.~Gao, ``Mobile edge
  computing and machine learning in the internet of unmanned aerial vehicles: a
  survey,'' \emph{ACM Computing Surveys}, vol.~56, no.~1, pp. 1--31, 2023.

\bibitem{yates2021age}
R.~D. Yates, Y.~Sun, D.~R. Brown, S.~K. Kaul, E.~Modiano, and S.~Ulukus, ``Age
  of information: An introduction and survey,'' \emph{IEEE Journal on Selected
  Areas in Communications}, vol.~39, no.~5, pp. 1183--1210, 2021.

\bibitem{13}
W.~Jiang, B.~Ai, C.~Shen, M.~Li, and X.~Shen, ``Age-of-information minimization
  for uav-based multi-view sensing and communication,'' \emph{IEEE Transactions
  on Vehicular Technology}, vol.~73, no.~1, pp. 1100--1114, 2024.

\bibitem{costa2016age}
M.~Costa, M.~Codreanu, and A.~Ephremides, ``On the age of information in status
  update systems with packet management,'' \emph{IEEE Transactions on
  Information Theory}, vol.~62, no.~4, pp. 1897--1910, 2016.

\bibitem{9}
X.~Qin, Y.~Li, N.~Ma, Y.~Zhang, K.~Han, L.~Meng, and P.~Zhang,
  ``Timeliness-oriented asynchronous task offloading in uav-edge-computing
  systems,'' \emph{IEEE Transactions on Network Science and Engineering},
  vol.~11, no.~1, pp. 900--912, 2024.

\bibitem{14}
W.~Jiang, C.~Shen, B.~Ai, and H.~Li, ``Peak age of information minimization for
  uav-aided wireless sensing and communications,'' in \emph{2021 IEEE
  International Conference on Communications Workshops (ICC Workshops)}, 2021,
  pp. 1--6.

\bibitem{15}
Y.~Qin, M.~A. Kishk, and M.-S. Alouini, ``On the peak aoi of uav-assisted iot
  networks: A stochastic geometry approach,'' \emph{IEEE Internet of Things
  Journal}, vol.~11, no.~5, pp. 8676--8689, 2024.

\bibitem{16}
H.~Li, J.~Zhang, H.~Zhao, Y.~Ni, J.~Xiong, and J.~Wei, ``Joint optimization on
  trajectory, computation and communication resources in information freshness
  sensitive mec system,'' \emph{IEEE Transactions on Vehicular Technology},
  vol.~73, no.~3, pp. 4162--4177, 2024.

\bibitem{17}
S.~Shen, H.~Yang, K.~Yang, K.~Wang, and G.~Zhang, ``Aoi-aware joint resource
  allocation in multi-uav aided multi-access edge computing systems,''
  \emph{IEEE Transactions on Network Science and Engineering}, vol.~11, no.~3,
  pp. 2596--2609, 2024.

\bibitem{20}
H.~Gai, H.~Zhang, S.~Guo, and D.~Yuan, ``Information freshness-oriented
  trajectory planning and resource allocation for uav-assisted vehicular
  networks,'' \emph{China Communications}, vol.~20, no.~5, pp. 244--262, 2023.

\bibitem{21}
S.~Wen, L.~Deng, and Z.~Liu, ``Joint channel allocation and power control for
  uplink noma-assisted multi-uav networks,'' \emph{Wireless Communications and
  Mobile Computing}, vol. 2021, no.~1, p. 8337419, 2021.

\bibitem{lu2022secure}
W.~Lu, Y.~Ding, Y.~Gao, Y.~Chen, N.~Zhao, Z.~Ding, and A.~Nallanathan, ``Secure
  noma-based uav-mec network towards a flying eavesdropper,'' \emph{IEEE
  Transactions on Communications}, vol.~70, no.~5, pp. 3364--3376, 2022.

\bibitem{ding2024collaborative}
Y.~Ding, Q.~Zhang, W.~Lu, N.~Zhao, A.~Nallanathan, X.~Wang, and X.~Yang,
  ``Collaborative communication and computation for secure uav-enabled mec
  against active aerial eavesdropping,'' \emph{IEEE Transactions on Wireless
  Communications}, vol.~23, no.~11, pp. 15\,915--15\,929, 2024.

\bibitem{li2023radio}
Y.~Li and A.~H. Aghvami, ``Radio resource management for cellular-connected
  uav: A learning approach,'' \emph{IEEE Transactions on Communications},
  vol.~71, no.~5, pp. 2784--2800, 2023.

\bibitem{li2022path}
Y.~Li, A.~H. Aghvami, and D.~Dong, ``Path planning for cellular-connected uav:
  A drl solution with quantum-inspired experience replay,'' \emph{IEEE
  Transactions on Wireless Communications}, vol.~21, no.~10, pp. 7897--7912,
  2022.

\bibitem{ding2023online}
Y.~Ding, Y.~Feng, W.~Lu, S.~Zheng, N.~Zhao, L.~Meng, A.~Nallanathan, and
  X.~Yang, ``Online edge learning offloading and resource management for
  uav-assisted mec secure communications,'' \emph{IEEE Journal of Selected
  Topics in Signal Processing}, vol.~17, no.~1, pp. 54--65, 2023.

\bibitem{24}
M.~N. Ndiaye, E.~H. Bergou, and H.~El~Hammouti, ``Age-of-information in
  uav-assisted networks: a decentralized multi-agent optimization,'' \emph{IEEE
  Wireless Communications and Networking Conference (WCNC)}, pp. 1--6, 2024.

\bibitem{25}
W.~Yuan, S.~Chen, H.~He, Y.~Hou, S.~Chen, X.~Tan, and J.~Yang, ``Hierarchical
  reinforcement learning based joint trajectory planning and resource
  allocation in uav-assisted iot-sensor networks,'' \emph{IEEE Transactions on
  Communications}, 2025.

\bibitem{li2025energy}
Y.~Li, A.~S. Madhukumar, T.~Zheng Hui~Ernest, G.~Zheng, W.~Saad, and
  A.~Hamid~Aghvami, ``Energy-efficient uav-driven multi-access edge computing:
  A distributed many-agent perspective,'' \emph{IEEE Transactions on
  Communications}, vol.~73, no.~9, pp. 8405--8420, 2025.

\bibitem{31}
Y.~Zhang, Z.~Kuang, Y.~Feng, and F.~Hou, ``Task offloading and trajectory
  optimization for secure communications in dynamic user multi-uav mec
  systems,'' \emph{IEEE Transactions on Mobile Computing}, vol.~23, no.~12, pp.
  14\,427--14\,440, 2024.

\bibitem{22}
H.~Wang, C.~Liu, X.~Hu, and M.~Peng, ``Task offloading and resource allocation
  for aoi and delay optimization in uav-enabled mec networks,'' in \emph{2025
  International Conference on Wireless Communications and Signal Processing
  (WCSP)}, 2025, pp. 01--07.

\bibitem{26}
Z.~Li, C.~Xu, Z.~Zhang, and R.~Wu, ``Deep reinforcement learning based
  trajectory design and resource allocation for task-aware multi-uav enabled
  mec networks,'' \emph{Computer Communications}, vol. 213, pp. 88--98, 2024.

\bibitem{32}
R.~Zhang, X.~Chen, M.~Liu, N.~Zhao, X.~Wang, and A.~Nallanathan, ``Uav relay
  assisted cooperative jamming for covert communications over rician fading,''
  \emph{IEEE Transactions on Vehicular Technology}, vol.~71, no.~7, pp.
  7936--7941, 2022.

\bibitem{27}
L.~Zhang, X.~Lu, J.~Liu, Y.~Zhang, J.~Chen, B.~Cao, and K.~Li, ``Multi-agent
  reinforcement learning for resource allocation in noma-enhanced aerial edge
  computing networks,'' \emph{Journal of Systems Architecture}, p. 103634,
  2025.

\bibitem{33}
X.~Liu, J.~Wang, N.~Zhao, Y.~Chen, S.~Zhang, Z.~Ding, and F.~R. Yu, ``Placement
  and power allocation for noma-uav networks,'' \emph{IEEE Wireless
  Communications Letters}, vol.~8, no.~3, pp. 965--968, 2019.

\bibitem{34}
X.~Zhou, J.~Xiong, H.~Zhao, X.~Liu, B.~Ren, X.~Zhang, J.~Wei, and H.~Yin,
  ``Joint uav trajectory and communication design with heterogeneous
  multi-agent reinforcement learning,'' \emph{Science China Information
  Sciences}, vol.~67, no.~3, p. 132302, 2024.

\bibitem{35}
Z.~Jia, J.~He, L.~He, M.~Sheng, J.~Liu, Q.~Wu, and Z.~Han, ``Dynamic trajectory
  optimization and power control for hierarchical uav swarms in 6g aerial
  access network,'' \emph{IEEE Transactions on Wireless Communications}, pp.
  1--1, 2025.

\bibitem{000610104600001}
W.-T. Li, M.~Zhao, Y.-H. Wu, J.-J. Yu, L.-Y. Bao, H.~Yang, and D.~Liu,
  ``Collaborative offloading for uav-enabled time-sensitive mec networks,''
  \emph{EURASIP JOURNAL ON WIRELESS COMMUNICATIONS AND NETWORKING}, vol. 2021,
  no.~1, JAN 6 2021.

\bibitem{11424589}
M.~Makin, A.~Celik, S.~Arzykulov, A.~M. Eltawil, and G.~Nauryzbayev, ``A
  unified optimization framework for multiple access in star-ris-aided
  full-duplex systems,'' \emph{IEEE Open Journal of the Communications
  Society}, vol.~7, pp. 2646--2663, 2026.

\bibitem{10552896}
F.~Chiariotti, ``Age of information analysis for a shared edge computing
  server,'' \emph{IEEE Transactions on Communications}, vol.~72, no.~12, pp.
  7826--7841, 2024.

\bibitem{36}
S.~Fu, B.~Wu, P.-H. Ho, and X.~Ling, ``Interference coordination in comp with
  transmission scheduling and game theoretical power reallocation,'' pp.
  4212--4217, 2012.

\bibitem{5756489}
Q.~Shi, M.~Razaviyayn, Z.-Q. Luo, and C.~He, ``An iteratively weighted mmse
  approach to distributed sum-utility maximization for a mimo interfering
  broadcast channel,'' \emph{IEEE Transactions on Signal Processing}, vol.~59,
  no.~9, pp. 4331--4340, 2011.

\bibitem{38}
J.~Ackermann, V.~Gabler, T.~Osa, and M.~Sugiyama, ``Reducing overestimation
  bias in multi-agent domains using double centralized critics,'' \emph{arXiv
  preprint arXiv:1910.01465}, 2019.

\bibitem{40}
Y.~Bai, H.~Zhang, and X.~Feng, ``Multi-uav cooperative obstacle avoidance path
  planning based on per-masac,'' pp. 168--172, 2025.

\bibitem{41}
A.~Pascual and S.~Y. Shin, ``Multi-agent deep reinforcement learning based on
  soft actor-critic for self-collaborating uavs in a swarm,'' pp. 346--348,
  2024.

\end{thebibliography}

\vfill
\end{document}